\newif\ifgptrevtex
\IfFileExists{revtex4-2.cls}{
 \gptrevtextrue
 \documentclass[reprint,amsmath,amssymb,aps]{revtex4-2}
}{
 \gptrevtexfalse
 \documentclass[11pt]{article}
 \usepackage[margin=1in]{geometry}
 \usepackage{amsmath,amssymb}
 \newenvironment{acknowledgments}{\section*{Acknowledgments}}{}
}
\usepackage{graphicx}
\usepackage{amsthm}
\usepackage{url}
\usepackage{xcolor}

\usepackage{tikz}
\usetikzlibrary{shapes.geometric,arrows.meta}
\theoremstyle{definition}
\newtheorem{definition}{Definition}
\theoremstyle{plain}
\newtheorem{theorem}{Theorem}
\newtheorem{lemma}{Lemma}
\newtheorem{proposition}{Proposition}
\newtheorem{corollary}{Corollary}
\newcommand{\conv}{\operatorname{conv}}
\newcommand{\cone}{\operatorname{cone}}
\tikzset{
 gpt state node/.style={regular polygon,regular polygon sides=3,
   shape border rotate=0,draw,fill=black,minimum size=6pt,inner sep=0pt},
 gpt effect node/.style={regular polygon,regular polygon sides=3,
   shape border rotate=180,draw,fill=white,minimum size=6pt,inner sep=0pt},
 gpt state bond/.style={line width=0.85pt},
 gpt effect bond/.style={line width=0.85pt,densely dashed},
 gpt wire/.style={line width=0.65pt},
 gpt title/.style={font=\bfseries\small\linespread{1}\selectfont,align=center},
 gpt text/.style={font=\small\linespread{1}\selectfont,align=center,execute at begin node={\hyphenpenalty=10000\exhyphenpenalty=10000}},
 gpt site/.style={font=\scriptsize,text=black!65,inner sep=1pt},
 gpt guide/.style={line width=0.4pt,densely dotted,black!25}
}

\newcommand{\gptdot}[2]{\fill (#1,#2) circle (1.1pt);}
\newcommand{\gptcup}[3]{%
 \draw[gpt state bond] (#1,#3)
 .. controls (#1,{#3-0.78}) and (#2,{#3-0.78}) .. (#2,#3);}
\newcommand{\gptcap}[3]{%
 \draw[gpt effect bond] (#1,#3)
 .. controls (#1,{#3+0.70}) and (#2,{#3+0.70}) .. (#2,#3);}
\newcommand{\gptlocalstate}[2]{%
 \node[gpt state node] at (#1,-0.95) {};
 \draw[gpt wire] (#1,-0.83)--(#1,0);
 \node[gpt text,anchor=north] at (#1,-1.18) {$#2$};}
\newcommand{\gptlocaleffect}[2]{%
 \node[gpt effect node] at (#1,0.95) {};
 \draw[gpt wire] (#1,0)--(#1,0.83);
 \node[gpt text,anchor=south] at (#1,1.18) {$#2$};}
\newcommand{\gptrole}[2]{%
 \node[gpt site,anchor=south west] at (#1+0.04,0.04) {$#2$};}

\newcommand{\GPTNotationFigure}{%
\begin{tikzpicture}[x=1cm,y=1cm]
 \node[gpt title] at (0,2.35) {(a) State};
 \gptlocalstate{0}{\omega^A}
 \gptrole{0}{A}
 \node[gpt text] at (0,-2.05) {local state};

 \node[gpt title] at (2.9,2.35) {(b) Effect};
 \gptlocaleffect{2.9}{e^A}
 \gptrole{2.9}{A}
 \node[gpt text] at (2.9,-2.05) {local effect};

 \node[gpt title] at (6.2,2.35) {(c) State};
 \gptcup{5.3}{7.1}{0}
 \gptrole{5.3}{A}\gptrole{7.1}{B}
 \node[gpt text] at (6.2,-1.05) {$\omega^{AB}$};
 \node[gpt text] at (6.2,-2.05) {bipartite state};

 \node[gpt title] at (10,2.35) {(d) Effect};
 \gptcap{9.1}{10.9}{0}
 \gptrole{9.1}{A}\gptrole{10.9}{B}
 \node[gpt text] at (10,1.05) {$e^{AB}$};
 \node[gpt text] at (10,-2.05) {bipartite effect};

 \node[gpt title] at (13.6,2.35) {(e) Pairing};
 \gptlocalstate{13.6}{\omega^A}
 \gptlocaleffect{13.6}{e^A}
 \gptdot{13.6}{0}\gptrole{13.6}{A}
 \node[gpt text] at (13.6,-2.05) {$e^\top\omega$};
\end{tikzpicture}%
}

\newcommand{\GPTElementaryFigure}{%
\begin{tikzpicture}[x=1cm,y=1cm]
 \gptlocalstate{0}{x}
 \gptcap{0}{2.0}{0}
 \gptcup{2.0}{4.0}{0}
 \node[gpt text] at (1.0,0.87) {$e_s^{YX'}$};
 \node[gpt text] at (3.0,-0.87) {$\omega_T^{XY}$};
 \draw[gpt wire] (4.0,0)--(4.0,0.87);
 \node[gpt text,anchor=south] at (4.0,1.03)
   {$N^{-1}TH_sx$};
 \gptdot{0}{0}\gptdot{2.0}{0}
 \gptrole{0}{X'}\gptrole{2.0}{Y}\gptrole{4.0}{X}
\end{tikzpicture}%
}

\newcommand{\GPTReuseFigure}{%
\begin{tikzpicture}[x=1cm,y=1cm]
 \foreach \x/\name in {0/A,2.7/B,5.4/C}{
  \draw[gpt guide] (\x,-0.35)--(\x,5.4);
  \node[gpt title] at (\x,5.75) {System $\name$};
 }
 \draw[-{Stealth[length=5pt]},line width=0.65pt]
   (-1.35,0.4)--(-1.35,5.1);
 \node[gpt text,rotate=90] at (-1.73,2.7) {time};

 \node[gpt state node] at (0,-0.12) {};
 \node[gpt text,anchor=east] at (-0.20,-0.12) {$x$};
 \draw[gpt wire] (0,0.02)--(0,1.2);
 \gptcup{2.7}{5.4}{0.9}
 \node[gpt text] at (4.05,0.10) {$\omega_i^{CB}$};
 \draw[gpt wire] (2.7,0.9)--(2.7,1.2);
 \draw[gpt wire] (5.4,0.9)--(5.4,3.8);
 \gptcap{0}{2.7}{1.2}
 \gptdot{0}{1.2}\gptdot{2.7}{1.2}
 \node[gpt text] at (1.35,1.98) {$e_0^{AB}$};
 \node[gpt text,anchor=west,text width=5.3cm,align=left]
  at (6.45,1.20)
  {\textbf{1. Apply $K_i$.}\\Prepare on $CB$.\\Measure $AB$.\\
   Output on $C$.};

 \gptcup{0}{2.7}{3.5}
 \node[gpt text] at (1.35,2.70) {$\omega_{\mathrm{id}}^{AB}$};
 \draw[gpt wire] (0,3.5)--(0,5.1);
 \draw[gpt wire] (2.7,3.5)--(2.7,3.8);
 \gptcap{2.7}{5.4}{3.8}
 \gptdot{2.7}{3.8}\gptdot{5.4}{3.8}
 \node[gpt text] at (4.05,4.58) {$e_0^{CB}$};
 \node[gpt text,anchor=west,text width=5.3cm,align=left]
  at (6.45,3.80)
  {\textbf{2. Return to $A$.}\\Prepare identity on $AB$.\\
   Measure $CB$. Output on $A$.};

 \node[gpt text,anchor=east] at (5.18,2.85) {$K_i x/N$};
 \node[gpt text,anchor=west] at (0.18,5.1) {$K_i x/N^2$};
\end{tikzpicture}%
}

\newcommand{\GPTClassificationFigure}{%
\begingroup\begin{tikzpicture}[x=1.10cm,y=1cm]
 \begin{scope}
  \node[gpt title] at (2,2.05)
    {(a) Even state to even effect};
  \gptlocalstate{0}{\omega^{\mathrm E}}
  \gptlocaleffect{4}{e^{\mathrm E}}
  \gptcap{0}{1}{0}\gptcup{1}{2}{0}
  \gptcap{2}{3}{0}\gptcup{3}{4}{0}
  \foreach \x in {0,1,2,3,4}{\gptdot{\x}{0}}
  \foreach \x/\r in {0/\mathrm E,1/\mathrm O,2/\mathrm E,3/\mathrm O,4/\mathrm E}
    {\gptrole{\x}{\r}}
  \node[gpt text,text width=5.6cm] at (2,-1.88)
    {$e^{\mathrm E}$ may be $e_F$.\\$\omega^{\mathrm E}$ may be $\widehat q$.};
 \end{scope}

 \begin{scope}[xshift=8.0cm]
  \node[gpt title] at (2,2.05)
    {(b) Odd effect to odd state};
  \gptlocaleffect{0}{e^{\mathrm O}}
  \gptlocalstate{4}{\omega^{\mathrm O}}
  \gptcup{0}{1}{0}\gptcap{1}{2}{0}
  \gptcup{2}{3}{0}\gptcap{3}{4}{0}
  \foreach \x in {0,1,2,3,4}{\gptdot{\x}{0}}
  \foreach \x/\r in {0/\mathrm O,1/\mathrm E,2/\mathrm O,3/\mathrm E,4/\mathrm O}
    {\gptrole{\x}{\r}}
  \node[gpt text,text width=5.6cm] at (2,-1.88) {All entries are nonnegative.};
 \end{scope}

 \begin{scope}[yshift=-4.8cm]
  \node[gpt title] at (2,2.05)
    {(c) Odd effect to even effect};
  \begin{scope}[xshift=0.55cm]
   \gptlocaleffect{0}{e^{\mathrm O}}
   \gptlocaleffect{3}{e^{\mathrm E}}
   \gptcup{0}{1}{0}\gptcap{1}{2}{0}\gptcup{2}{3}{0}
   \foreach \x in {0,1,2,3}{\gptdot{\x}{0}}
   \foreach \x/\r in {0/\mathrm O,1/\mathrm E,2/\mathrm O,3/\mathrm E}
     {\gptrole{\x}{\r}}
  \end{scope}
  \node[gpt text,text width=5.6cm] at (2,-1.88)
    {$e^{\mathrm E}$ may be $e_F$.\\The odd endpoint is ordinary.};
 \end{scope}

 \begin{scope}[xshift=8.0cm,yshift=-4.8cm]
  \node[gpt title] at (2,2.05)
    {(d) Even state to odd state};
  \begin{scope}[xshift=0.55cm]
   \gptlocalstate{0}{\omega^{\mathrm E}}
   \gptlocalstate{3}{\omega^{\mathrm O}}
   \gptcap{0}{1}{0}\gptcup{1}{2}{0}\gptcap{2}{3}{0}
   \foreach \x in {0,1,2,3}{\gptdot{\x}{0}}
   \foreach \x/\r in {0/\mathrm E,1/\mathrm O,2/\mathrm E,3/\mathrm O}
     {\gptrole{\x}{\r}}
  \end{scope}
  \node[gpt text,text width=5.6cm] at (2,-1.88) {All entries are nonnegative.};
 \end{scope}

 \begin{scope}[yshift=-11.4cm]
  \node[gpt title] at (2,3.0) {(e) Alternating cycle};
  \draw[gpt state bond] (0,0) .. controls (1,-0.55) and (3,-0.55) .. (4,0);
  \draw[gpt effect bond] (4,0) .. controls (4.55,0.55) and (4.55,1.45) .. (4,2);
  \draw[gpt state bond] (4,2) .. controls (3,2.55) and (1,2.55) .. (0,2);
  \draw[gpt effect bond] (0,2) .. controls (-0.55,1.45) and (-0.55,0.55) .. (0,0);
  \gptdot{0}{0}\gptdot{4}{0}\gptdot{4}{2}\gptdot{0}{2}
  \node[gpt site,anchor=north east] at (-0.08,-0.06) {$\mathrm E$};
  \node[gpt site,anchor=north west] at (4.08,-0.06) {$\mathrm O$};
  \node[gpt site,anchor=south west] at (4.08,2.06) {$\mathrm E$};
  \node[gpt site,anchor=south east] at (-0.08,2.06) {$\mathrm O$};
  \node[gpt text] at (2,-0.82) {state $\omega_1$};
  \node[gpt text] at (2,1.82) {state $\omega_2$};
  \node[gpt text,anchor=west] at (0.12,1) {effect $e_2$};
  \node[gpt text,anchor=east] at (3.88,1) {effect $e_1$};
  \node[gpt text,text width=5.8cm] at (2,-1.55)
   {No open endpoints.};
 \end{scope}
\end{tikzpicture}\endgroup%
}

\newcommand{\GPTConditioningFigure}{%
\begin{tikzpicture}[x=1cm,y=1cm]
 \begin{scope}
  \node[gpt title] at (1.1,4.35) {(a) Retain $A$};
  \gptcup{0}{2.2}{0}
  \node[gpt text] at (1.1,-0.85) {$\omega^{AB}$};
  \draw[gpt wire] (0,0)--(0,2.2);
  \draw[gpt wire] (2.2,0)--(2.2,1.0);
  \node[gpt effect node] at (2.2,1.12) {};
  \gptdot{2.2}{0.83}%
  \node[gpt text,anchor=west] at (2.4,1.1) {$e^B$};
  \node[gpt text,anchor=south] at (0,2.3) {$\sigma^A$};
  \node[gpt site] at (-0.2,0.35) {$A$};
  \node[gpt site] at (2.4,0.35) {$B$};
 \end{scope}
 \begin{scope}[xshift=4.5cm]
  \node[gpt title] at (1.1,4.35) {(b) Retain $B$};
  \gptcup{0}{2.2}{0}
  \node[gpt text] at (1.1,-0.85) {$\eta^{AB}$};
  \draw[gpt wire] (2.2,0)--(2.2,2.2);
  \draw[gpt wire] (0,0)--(0,1.0);
  \node[gpt effect node] at (0,1.12) {};
  \gptdot{0}{0.83}%
  \node[gpt text,anchor=east] at (-0.2,1.1) {$f^A$};
  \node[gpt text,anchor=south] at (2.2,2.3) {$\tau^B$};
  \node[gpt site] at (-0.2,0.35) {$A$};
  \node[gpt site] at (2.4,0.35) {$B$};
 \end{scope}
 \begin{scope}[xshift=9.3cm]
  \node[gpt title] at (1.8,4.35) {(c) Retain both outputs};
  \gptcup{0}{1.65}{0}
  \node[gpt text] at (0.825,-0.85) {$\omega^{AB}$};
  \draw[gpt wire] (0,0)--(0,3.3);
  \draw[gpt wire] (1.65,0)--(1.65,0.7);
  \node[gpt effect node] at (1.65,0.83) {};
  \gptdot{1.65}{0.55}
  \node[gpt text,anchor=west] at (1.87,0.83) {$e^B$};
  \gptcup{1.65}{3.3}{1.95}
  \node[gpt text] at (2.95,1.0) {$\eta^{A'B}$};
  \draw[gpt wire] (1.65,1.95)--(1.65,3.3);
  \draw[gpt wire] (3.3,1.95)--(3.3,2.72);
  \node[gpt effect node] at (3.3,2.85) {};
  \gptdot{3.3}{2.57}
  \node[gpt text,anchor=west] at (3.51,2.85) {$f^{A'}$};
  \node[gpt text,anchor=south] at (0,3.36) {$\sigma^A$};
  \node[gpt text,anchor=south] at (1.65,3.36) {$\tau^B$};
  \gptrole{0}{A}\gptrole{1.65}{B}
  \node[gpt site,anchor=south west] at (3.35,1.97) {$A'$};
 \end{scope}
\end{tikzpicture}%
}

\newcommand{\GPTUnrestrictedFigure}{%
\begin{tikzpicture}[x=1cm,y=1cm]
 \foreach \x/\name in {0/A_0,2.7/B,5.4/A_1}{
  \draw[gpt guide] (\x,-0.4)--(\x,6.6);
  \node[gpt title] at (\x,7.0) {$\name$};
 }
 \draw[-{Stealth[length=5pt]}] (-1.1,0)--(-1.1,6.1);
 \node[gpt text,rotate=90] at (-1.5,3.0) {time};
 \node[gpt state node] at (0,-0.15) {};
 \node[gpt text,anchor=east] at (-0.2,-0.15) {$\widehat q$};
 \draw[gpt wire] (0,0)--(0,1.2);
 \gptcup{2.7}{5.4}{0.9}
 \node[gpt text] at (4.05,0.1) {$\omega_{i_1}^{A_1B}$};
 \draw[gpt wire] (2.7,0.9)--(2.7,1.2);
 \draw[gpt wire] (5.4,0.9)--(5.4,4.0);
 \gptcap{0}{2.7}{1.2}
 \gptdot{0}{1.2}\gptdot{2.7}{1.2}
 \node[gpt text] at (1.35,2.0) {$e_0^{A_0B}$};
 \node[gpt text,anchor=west,text width=4.6cm,align=left] at (6.25,1.4)
  {\textbf{1. First letter.}\\Prepare on $A_1B$.\\Measure $A_0B$.\\
   Output $K_{i_1}\widehat q/N$ on $A_1$.};
 \gptcup{0}{2.7}{3.7}
 \node[gpt text] at (1.35,2.9) {$\omega_{i_2}^{A_0B}$};
 \draw[gpt wire] (0,3.7)--(0,6.0);
 \draw[gpt wire] (2.7,3.7)--(2.7,4.0);
 \gptcap{2.7}{5.4}{4.0}
 \gptdot{2.7}{4.0}\gptdot{5.4}{4.0}
 \node[gpt text] at (4.05,4.8) {$e_0^{A_1B}$};
 \node[gpt text,anchor=west,text width=4.6cm,align=left] at (6.25,4.1)
  {\textbf{2. Second letter.}\\Prepare on $A_0B$.\\Measure $A_1B$.\\
   Output $K_{i_2} K_{i_1}\widehat q/N^2$ on $A_0$.};
 \node[gpt text,anchor=west] at (0.2,6.0)
  {$N^{-2}K_{i_2}K_{i_1}\widehat q$};
\end{tikzpicture}%
}

\begin{document}

\title{Undecidability of consistency of generalised probabilistic theories with a finite number of systems}
\ifgptrevtex
 \author{Serge Massar}
 \email{serge.massar@ulb.be}
 \affiliation{Laboratoire d’Information Quantique CP224, Universit\'e libre de Bruxelles (ULB), Avenue F. D. Roosevelt 50, 1050 Bruxelles, Belgium}
\else
 \author{Serge Massar\\
 {\small Laboratoire d’Information Quantique CP224, Universit\'e libre de Bruxelles (ULB)}\\
 {\small Avenue F. D. Roosevelt 50, 1050 Bruxelles, Belgium}\\
 {\small\texttt{serge.massar@ulb.be}}}
\fi
\date{December 2026}
\ifgptrevtex\else\maketitle\fi
\begin{abstract}
Generalized probabilistic theories (GPTs) provide a unifying framework encompassing classical and quantum theories as well as hypothetical alternatives. Given a finite list of states and effects, each involving one or two systems, we ask whether they can all belong to a consistent GPT. We show that this question is undecidable. The proof uses repeated teleportation to generate new states that can be tested against the supplied effects. An inconsistency may appear only after a long sequence of such steps. The proof works with just three systems of local dimension \(10\), which can be measured and prepared again. This extends our earlier undecidability result for an infinite chain of systems.
\end{abstract}
\ifgptrevtex\maketitle\fi

\section{Introduction}

Generalised probabilistic theories (GPTs) \cite{
M63,L70,BL70,G73,M69,M74,HN74,H01,B07,CDAP10,H11,MM11,BW19} are a framework for formulating physical theories which encompasses both classical and quantum mechanics, as well as theories not encountered in nature but of conceptual interest. GPTs  are the basis for many of the modern axiomatic approaches to quantum theory. They provide a framework for the study of nonlocal correlations stronger than those allowed by quantum mechanics \cite{B07,P14}. They have been used to show that many properties 
initially thought to be unique to quantum theory are in fact  more general, including  no-cloning and no-broadcasting \cite{BBLW07}, contextuality
\cite{S21,SW21}, aspects of  thermodynamics \cite{SW14,CG15}, resource theories \cite{TR19}, and computational complexity \cite{LB15,BBH19}. For reviews on GPTs, see e.g. \cite{JH14,W18,P23}.

Recent work has investigated the consequences of  iterated entanglement swapping in GPTs and in particular the CHSH values which can be attained in this way, see \cite{DLG24,DG26,Lisboa26}. 
An issue raised in  \cite{DLG24} is that ``there seems to be no general framework for constructing GPTs in which
entanglement swapping is a well-defined operation.''
In the same work, the authors give an algorithmic construction for extending specified bipartite state and effect cones to a multipartite GPT.
Positivity under composition in operational theories was discussed from a different point of view in~\cite[Secs.~7.11 and~7.12]{Hardy26}.

In~\cite{Massar26} we addressed the question raised in \cite{DLG24}.
We showed that certain consistency questions for extensions of GPTs are
undecidable. These include the problem of adding discrete time dynamics, i.e. adding transformations, and the problem of including entangled states and effects. It was shown that
there  cannot exist an effective procedure, i.e. a finite time algorithm \cite{T36}, for deciding whether such extensions  are compatible with the axioms of GPTs.

In~\cite{Massar26}, the undecidability result for bipartite states
and effects was established on an infinite chain. The witnesses
use finite portions of that chain, with no common bound on their size.
Here we ask whether the undecidability persists with a fixed bound on the
number of systems present simultaneously. We show that three reusable
systems suffice.

We consider two different notions of number of systems. We suppose that there are a finite number of system types,  say (to take a physical analogy), an electron, a photon, a proton, etc. each having a finite dimensional space. 
In the first version, which we call \emph{unrestricted supply}, arbitrarily many systems of each type may coexist at any time. 
In the second version, which we call \emph{limited supply}, at most one system of each type can exist at any time. In the second version, individual 
systems, or pairs of systems, can  be measured, and their state thereby destroyed. One can then prepare these systems in a new (possibly entangled) state.  In the tensor notation we introduce below, each system is assigned to a slot.
The limited supply condition  imposes one
available slot per system type, whereas the unrestricted supply condition allows arbitrarily many
slots of each type. In Ref.~\cite{Massar26}, the sites of the infinite chain carry distinct labels and correspond to distinct slots.

We suppose that a finite list of states and effects, each involving one or two systems, is provided. 
We ask whether these supplied single-system and bipartite
preparations and measurements admit a multipartite GPT completion, i.e. whether they can be included in a consistent multipartite GPT.
For each supply condition, we show that this problem is undecidable. 

We show that this undecidability holds for two system types under unrestricted supply and three under limited supply, each of local dimension 10. The input data specify one local state and one binary local measurement in both cases. There are five bipartite states and one binary bipartite measurement under unrestricted supply, and six bipartite states and two binary bipartite measurements under limited supply.
The local operations and the bipartite data are separately consistent
in the instances used in the reductions.
One can also replace the local states and measurements by bipartite states and measurements, keeping as sole local primitive the possibility to discard a system (in quantum mechanics, tracing over a system to obtain a reduced density matrix).

Our reduction uses Claus's construction for probabilistic
automata \cite{Claus81} in Rote's formulation \cite{Rote24}, which
incorporates Neary's five-pair bound for the Post correspondence
problem \cite{Neary15}. This result is itself based on a long history
of work on undecidability for probabilistic automata and matrix
problems, see e.g. 
\cite{rabin1963,paz1971,B74,BMT77,blondel2003,H07,gimbert2010,BT00}.

\section{Single-system GPTs}
\label{sec:definitions}

We recall the formulation of generalised probabilistic theories. 

\subsection{Notation}

Throughout, we use
finite-dimensional real vector spaces. We denote such a finite-dimensional real vector space by $V$, and its dual by $V^*$.

For a set $G$ in a real vector space, 
$\conv(G)$ denotes its convex hull,
$\cone(G)$ 
its finite nonnegative linear combinations and $\overline{\cone}(G)$ their
closure. A cone $C$ is pointed if $v\in C$ and $-v \in C$ implies that $v=0$. A cone is generating if it
 spans its
ambient space. A cone is proper if it is closed, convex, pointed and generating.

For a vector $x\in \mathbb R^n$ and $a,b \in \mathbb R$ , $a \geq x\geq b$ means that all components of $x$ satisfy the inequality. In particular $x \geq 0$ means that all components of $x$ are nonnegative.

We denote by $\{b_a^{(n)}\}$  the standard basis in $\mathbb R^n$. (The dimension superscript  will be omitted when it is clear from the context).

\subsection{State and effect cones}
\label{sec:axioms}

\begin{definition}[single-system GPT]
\label{def:single-system-gpt}
A single-system GPT is a triple
$\mathsf G=(C(\mathcal S),C(\mathcal E),u)$, where
$C(\mathcal S)\subseteq V$ is the state cone,
$C(\mathcal E)\subseteq V^*$ is the effect cone, and
$u\in V^*$ is the unit effect, satisfying the following conditions. 
\begin{enumerate}
\item\textbf{State and effect cones.}
The state cone $C(\mathcal S)\subseteq V$ and effect cone
$C(\mathcal E)\subseteq V^*$ are proper. The effect cone is a subset of the dual of the state cone:
\begin{equation}
 e^\top\omega\geq0\qquad \forall
 \omega\in C(\mathcal S),\ e\in C(\mathcal E).
 \label{eq:positivity}
\end{equation}
The effect cone need not be the full dual of the
state cone \cite{JL13}.
\item \textbf{Normalisation.}
The unit effect satisfies $u\in\operatorname{int}C(\mathcal E)$ and is therefore strictly positive on nonzero states. Normalised
states are the set 
\begin{equation}
\mathcal S=\{\omega\in C(\mathcal S):(u)^\top\omega=1\}.
 \label{eq:normalised}
\end{equation}

A state $\omega$ has  \emph{weight}  $u^\top\omega$. A state with weight $u^\top\omega \in [0,1[$ is called \emph{subnormalised}.

The \emph{physical effects} are the set
\begin{equation}
 \mathcal E=C(\mathcal E)\cap
 \bigl(u-C(\mathcal E)\bigr).
 \label{eq:physical}
\end{equation}
Thus $e$ is physical if both $e$ and $u-e$ belong to the effect cone.
The cones and the unit determine the normalised state space $\mathcal S$
and the physical effect space $\mathcal E$ through
Eqs.~\eqref{eq:normalised} and~\eqref{eq:physical}. 

\item  \textbf{Measurements.}
A measurement
is a finite indexed family of effects $M=\{e_k\}$ in the effect cone satisfying
\begin{equation}
 \sum_k e_k=u.
 \label{eq:measurement}
\end{equation}

Given a normalised state $\omega$ and a measurement $M=\{e_k\}$, the probability for the measurement to yield outcome $k$ is
\begin{equation}
P(k\vert \omega) = e_k^\top \omega.
 \label{eq:measurement-P}
\end{equation}
For a normalised state these probabilities are nonnegative and sum to one.

Given a measurement $M=\{e_k\}$, condition \eqref{eq:measurement} implies that 
 all the $e_k$ are physical.
Summing the effects of a subset of outcomes is 
called \emph{coarse-graining} and gives another
physical effect. 
\end{enumerate}
\end{definition}

\subsection{Classical theory}

Classical probability theory is given by:

\begin{definition}[Classical theory]
\label{def:classicaltheory} 
The classical theory with $n$ labels has state cone 
\begin{equation}
C(\mathcal S_{\mathrm{cl}}^{(n)})= \mathbb R_+^n = \{ x \in  \mathbb R^n : x \geq 0\}
\end{equation}
and unit 
\begin{equation}
u_{\mathrm{cl}}^{(n)}=(1,\ldots,1)^\top .
\end{equation}
Normalised states are the probability simplex
\begin{equation}
\mathcal S_{\mathrm{cl}} ^{(n)} = \{ x \in  \mathbb R^n : x_i\geq 0 ; \sum_i x_i =1\} .
\end{equation}
 
The effect cone is $C(\mathcal E_{\mathrm{cl}}^{(n)})=\mathbb R_+^n$.
Physical effects are the vectors in $[0,1]^n$, whose extreme points
are all the $0$--$1$ vectors:
\begin{equation}
\mathcal E_{\mathrm{cl}}^{(n)}
=\{e\in\mathbb R^n:0\leq e\leq u_{\mathrm{cl}}^{(n)}\}
=\conv\{v:v\in\{0,1\}^n\}.
\end{equation}
The basis vectors $b_i^{(n)}$ are the effects which read out the classical label.  

Composite states are joint
probability distributions. 

The uniform probability distribution (more generally the uniform state) is 
\begin{equation}
\omega_0^{(n)}=\frac{u_{\mathrm{cl}}^{(n)}}{n} .
\label{eq:uniform}
\end{equation}
\end{definition}

Any vector $x \in \mathbb R^n$ 
that belongs to $\mathcal S_{\mathrm{cl}} ^{(n)}$, i.e. which satisfies $x \geq 0$ and $u_{\mathrm{cl}}^\top x=1$, is called a \emph{probability vector}.

\section{Multipartite GPTs and consistency}
\label{sec:definitions-2}

\subsection{Composites and supply conditions}
\label{sec:axioms-2}

A GPT can contain multiple systems, giving rise to the notion of composite systems. 

A \emph{system type} \cite{B07} specifies a kind of system.
For example, a
type might describe the polarisation degree of freedom of a photon;
two distinguishable photons are two instances of that type.

\begin{definition}[System types]
\label{def:systemtype}
A system type specifies a finite-dimensional real vector space
and a unit effect. A fully specified local GPT also assigns state and
effect cones to that type. In the consistency question the local cones are to be chosen. Distinct elementary systems
of type $A$ will be denoted $A^{(1)},A^{(2)},\ldots$.  Systems
of different types may have isomorphic vector spaces or even identical
local GPTs. 

Given a finite set of distinct elementary systems $\Lambda$, with $t(j)$
the type of instance $j$, the composite vector space and unit effect are
\begin{equation}
 V^\Lambda=\bigotimes_{j\in\Lambda}V^{t(j)},
 \qquad u^\Lambda=\bigotimes_{j\in\Lambda}u^{t(j)}.
 \label{eq:composite}
\end{equation}
Thus repeated types contribute distinct tensor factors.
For the empty collection, the vector space is $\mathbb R$, the
unit is $1$, and the state and effect cones are both $\mathbb R_{\geq 0}$.

\end{definition}

A normalised composite state is \emph{separable} if it is a convex combination of product states, and is \emph{entangled} otherwise.

We consider two supply conditions:
\begin{definition}[Unrestricted supply]
\label{def:unrestrictedsupply}
Any finite number of distinct
 systems of each type may be present simultaneously. An operation
 specified for certain types may be applied to any distinct instances
 of those types. All experiments are finite, but there is no common
 bound on the number of systems.
 \end{definition}
 
  Under unrestricted supply we require all finite collections of system instances. Relabelling instances transports their cones by the corresponding tensor
permutation. 

\begin{definition}[Limited supply]
\label{def:limited supply}
At most one system of each type can
 exist at any time. Equivalently, there is one available \emph{slot} per
 type. Measurement or discarding frees the slot for a new preparation.
 Successive occurrences of a type can be distinguished by superscripts,
 but they cannot overlap in time.
\end{definition} 
 
Under limited
supply we require composite states and effects only for sets with at most one instance of
each type.

\subsection{Causal experiments and their graphs}
\label{sec:causal}

The primitive operations are specified preparations of normalised states and
specified \emph{destructive measurements}. A preparation creates the specified systems.
A destructive measurement consumes its input systems and leaves all
other systems available.
A system can be \emph{discarded}, which is equivalent to applying a measurement consisting only of the unit effect.
We allow probabilistic choices and choices based
on past outcomes. No operation may depend on a future outcome.

\begin{definition}[Causal experiment]
\label{def:causalexpt} 
 A causal experiment is a finite protocol consisting of the allowed primitive
 operations. 
A causal experiment can be described by a graph.
The graph has preparation and measurement vertices, with a
wire for each system occurrence. A wire is directed from its preparation
to the measurement that consumes it. 
The graph must admit an ordering of its vertices for which every
preparation precedes the measurements consuming its outputs. 
Outcome-dependent protocols impose
their specified temporal order. 
 At the end of the experiment, all  systems have been measured (possibly using the unit effect, i.e. discarded).
 In the case of limited supply, at
every stage, at most one live wire can have each type label.  (No such condition applies in the unrestricted supply scenario).
 \end{definition}

Given a causal experiment, fixing an outcome at every measurement gives a closed tensor network.
Contracting every state index with its incident effect index gives the
scalar outcome weight of that sequence. Keeping conditional states subnormalised
includes all earlier outcome probabilities in this contraction. The
scalar weights of independent components multiply. Mixtures and coarse-grainings
combine scalar weights with nonnegative coefficients. Summing over all outcomes
of a finite experiment gives one, by the measurement and preparation
normalisation identities. Consistency will impose that all the weights are nonnegative. When this holds, the weights are the outcome probabilities.

\begin{figure*}[htbp]
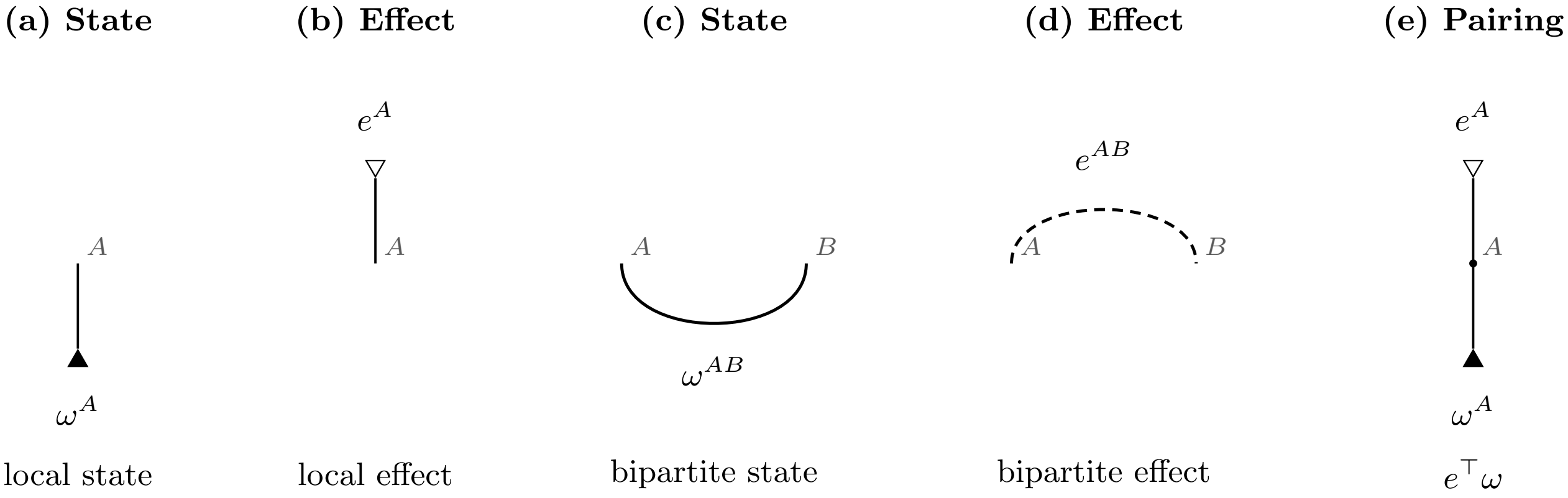

 \centering\resizebox{0.94\linewidth}{!}{\GPTNotationFigure}
 \caption{\label{fig:notation}Tensor notation. A filled upward triangle
 is a local state. An open downward triangle is a local effect. Solid
 cups are bipartite states and dashed caps are bipartite effects.
 A dot marks a contraction between matching state and effect indices.
 }
\end{figure*}

Figure~\ref{fig:notation} shows the tensor notation.

\subsection{Conditional states and effects}
\label{sec:conditioning}

\begin{definition}[Conditional states]
\label{def:condstate}  
Given two disjoint systems $X,Y$, a normalised joint state
$\omega^{XY}$ and a physical effect $e^Y$, the conditional state of $X$ given outcome $e^Y$ is obtained by the contraction
\begin{equation}
 \omega^{XY},e^Y\longmapsto
 (\operatorname{id}_X\otimes(e^Y)^\top)\omega^{XY}.
 \label{eq:cond-state}
\end{equation}
Its weight is the probability of outcome $e^Y$ in a measurement
containing that effect. The conditional state is normalised when
the outcome has probability one.
\end{definition}

\begin{definition}[Conditional effects]
\label{def:condeffect}  
Given a physical joint effect $e^{XY}$ and a normalised state $\omega^X$, the conditional effect on $Y$ given state $\omega^X$ is obtained by the contraction
\begin{equation}
 e^{XY},\omega^X\longmapsto
 ((\omega^X)^\top\otimes\operatorname{id}_Y)e^{XY}.
  \label{eq:cond-effect}
\end{equation}
\end{definition}
These two contractions are dual at the level of tensors. 

\subsection{Multipartite GPT}

In a multipartite GPT, any finite causal experiment built from
its preparations and measurements is allowed if it respects the supply
condition. We follow Dmello, Ligthart and Gross \cite[Definition~1]{DLG24},
adapting their definition to also comprise the limited supply case.

\begin{definition}[Multipartite GPT] 
\label{Def:MultiGPT}
A multipartite GPT has the following data and properties.
\begin{enumerate}
\item A supply condition (limited or unrestricted).
\item Finitely many system types.
\item A single-system GPT for each type.
\item As described in Eq. \eqref{eq:composite}, for every finite set of systems \(\Lambda\) allowed by the supply condition, it assigns a GPT \(G^\Lambda\) satisfying Definition \ref{def:single-system-gpt} on the tensor product $V^\Lambda$ of the individual vector spaces, with the unit effect being the product of the units for each system. On a singleton, \(G^\Lambda\) is the GPT of the corresponding type. Relabelling instances of the same type acts by the corresponding tensor permutation.
\item  The state and effect cones are closed under tensor products on disjoint collections of systems whose union is allowed by the supply condition. In other words, let \(\Lambda_1\) and \(\Lambda_2\) be two collections of systems with no system in common, and suppose the supply condition allows all systems in their union to be present at the same time. If \(\omega_1\) and \(\omega_2\) belong to the state cones on \(\Lambda_1\) and \(\Lambda_2\), respectively, then \(\omega_1\otimes\omega_2\) must belong to the state cone on \(\Lambda_1\cup\Lambda_2\). Similarly, if \(e_1\) and \(e_2\) belong to the respective effect cones, then \(e_1\otimes e_2\) must belong to the effect cone on \(\Lambda_1\cup\Lambda_2\).
\item The state and effect cones are  closed under conditioning, whenever the collections involved are allowed. That is, let \(\Lambda_1\) and \(\Lambda_2\) be two collections of systems with no system in common, and suppose the supply condition allows all systems in their union to be present at the same time. Take a state from the state cone on \(\Lambda_1\cup\Lambda_2\) and an effect from the effect cone on \(\Lambda_2\). Contracting the joint state with that effect along the \(\Lambda_2\) tensor legs gives a conditional state, which must belong to the state cone on \(\Lambda_1\).
Similarly, take an effect from the effect cone on \(\Lambda_1\cup\Lambda_2\) and a state from the state cone on \(\Lambda_2\). Contracting the joint effect with that state along the \(\Lambda_2\) tensor legs gives a conditional effect, which must belong to the effect cone on \(\Lambda_1\).
\end{enumerate}
\end{definition}

Note that, given a joint measurement on \(\Lambda_1\cup\Lambda_2\)  and a normalised state on \(\Lambda_2\), contracting the joint effects with that state along the \(\Lambda_2\) tensor legs gives a conditional measurement.

Note that products of 
local effect cones span $(V^\Lambda)^*$ since the local effect cones are full dimensional. Thus, if two composite states give
the same probabilities for all products of local effects, they are equal since their difference
pairs to zero with the entire dual space and is zero. This is called \emph{local tomography}.

We now show that our definition of multipartite GPT allows for all possible causal experiments.

\begin{lemma}[Nonnegative weights of causal branches]
\label{lem:branch-positivity}
Consider a multipartite GPT according to Definition~\ref{Def:MultiGPT}.
Consider a causal experiment which uses preparations and measurements
of the multipartite GPT and is allowed by its supply condition.
Fix the outcomes at every measurement. The resulting scalar weight
is nonnegative.
\end{lemma}

\begin{proof}
Fix an outcome branch and follow its operations in time order. Let \(R\) be the collection of systems currently live, and let \(\sigma^R\) be their joint state tensor, including the weights of the outcomes selected so far. We show that \(\sigma^R\) stays in the state cone on \(R\). For the empty collection, the state cone is \(\mathbb R_{\geq 0}\), and the branch starts with scalar state \(1\).
\begin{itemize}
\item A preparation of \(\omega^P\) on free systems \(P\) replaces \(\sigma^R\) by \(\sigma^R\otimes\omega^P\). The definition allows \(R\cup P\) to be live together, so product closure (Definition \ref {Def:MultiGPT}.5) implies that this tensor is in the state cone on \(R\cup P\).
\item A measurement on \(M\subseteq R\), with selected outcome \(e^M\), contracts the \(M\) legs of \(\sigma^R\) with \(e^M\). Conditioning (Definition \ref {Def:MultiGPT}.6) puts the resulting tensor in the state cone on \(R\setminus M\). 
\item If the measurement consumes all live systems, the result is the scalar pairing of a cone effect and a cone state, which is nonnegative by the single-system GPT axioms applied to \(G^R\) (Definition \ref {Def:MultiGPT}.4).
\end{itemize}
Classical random choices multiply the branch state by nonnegative factors. At the end, every system has been consumed and the remaining scalar is the weight of the chosen branch. It is nonnegative.
\end{proof}

\subsection{The consistency questions}
\label{sec:consistency}

The consistency questions take a finite description of the system
types, supply condition, and candidate preparations and measurements.
Below we use tensors with rational coefficients. However, many other
constructions are also possible, so long as they have a finite description.

\begin{definition}[Input for consistency questions]
\label{def:inputconsistency}  
The input consists of 
\begin{enumerate}
\item Whether one is in the limited or unrestricted supply scenario;
\item The list of system types, and the dimensionality of each system type; 
\item Local units for each system type, which are vectors with rational coefficients;
 \item Finitely many candidate single-system or multipartite
preparations with rational coefficients. Each preparation
$\omega^\Lambda$ on a specified allowed collection $\Lambda$ is normalised, i.e. must satisfy
$(u^\Lambda)^\top\omega^\Lambda=1$, where $u^\Lambda$ is the
product unit from Eq.~\eqref{eq:composite}.
\item Finitely many candidate single-system or multipartite
measurements, each on a specified allowed collection $\Lambda$.
The outcome effects have rational coefficients and sum to the
product unit $u^\Lambda$.
\end{enumerate}
\end{definition}

\begin{definition}[Consistency of an input]
\label{def:causalconsistencyA}  
The input data are consistent if there exists a multipartite GPT
according to Definition~\ref{Def:MultiGPT} with the same supply condition,
system types, dimensions and local units, whose cones contain the
supplied preparations and measurement outcomes on their specified
collections. Such a multipartite GPT is called a \emph{GPT completion}
of the input.
\end{definition}

It is useful to define a weaker condition as follows. 

\begin{definition}[Causal consistency of an input]
\label{def:causalconsistencyB}  
The input data are causally consistent if every finite causal experiment
built from the supplied primitives, consistent with the specified supply scenario, has nonnegative outcome
weight. 
\end{definition}

Every consistent input is causally consistent by
Lemma~\ref{lem:branch-positivity}.
The converse is not necessarily true. For the positive instances
in the reductions below, we will first establish causal consistency
after adjoining suitable local GPTs and then construct a GPT completion.

With unrestricted supply, a conditional state or effect can be used
inside a larger experiment by substituting its implementing protocol
and providing additional system instances. For a conditional preparation,
the selected branch retains its success probability. (Its normalised
output is not thereby a deterministic primitive preparation). 

\begin{figure*}[htbp]
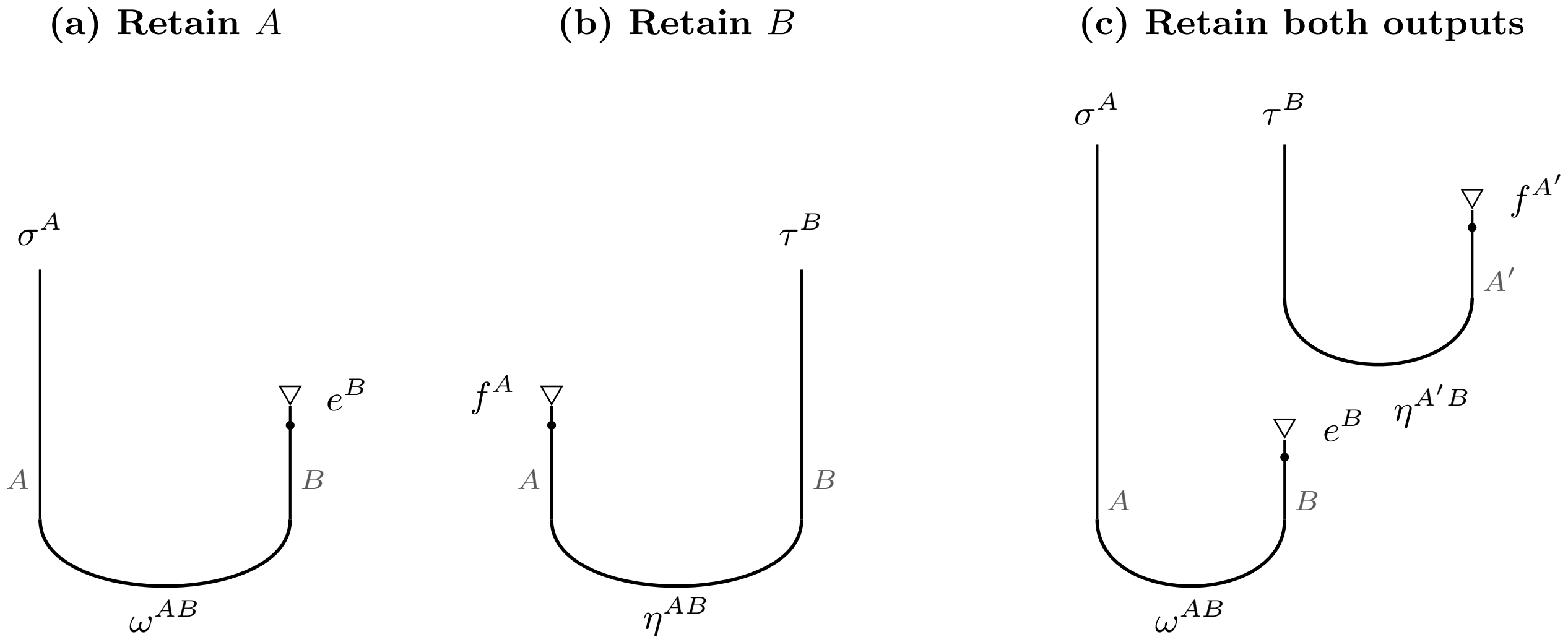

 \centering\resizebox{0.94\linewidth}{!}{\GPTConditioningFigure}
 \caption{\label{fig:conditioning} Conditional-state preparation.
 (a) Measuring $B$ after preparing $\omega^{AB}$ leaves $\sigma^A$.
 (b) Measuring $A$ after preparing $\eta^{AB}$ leaves $\tau^B$.
 (c) Implementing both procedures while retaining both outputs requires
 at least three live systems. The diagram first retains $A$ and frees
 $B$. The second preparation would then use the free $B$ and a fresh
 instance $A'$ of type $A$, since $A$ is still occupied. In the limited supply scenario, with one slot
 per type, the first retained output occupies a slot needed by the
 second preparation.}
\end{figure*}

With limited
supply, occupied slots can obstruct such substitution. Consider the
following two procedures, each of which is individually causal:
\begin{equation}
 \sigma^A=(\operatorname{id}_A\otimes(e^B)^\top)\omega^{AB},
 \qquad
 \tau^B=((f^A)^\top\otimes\operatorname{id}_B)\eta^{AB}.
 \label{eq:incompatible-preparations}
\end{equation}
Each can be performed using only slots $A,B$. But after preparing
$\sigma^A$ and keeping its output, one cannot prepare $\eta^{AB}$ since
slot $A$ is still occupied. Reversing the order leaves $B$ occupied
and prevents preparing $\omega^{AB}$. Thus these two  procedures
cannot  be combined to prepare $\sigma^A\otimes\tau^B$. 
Figure~\ref{fig:conditioning} illustrates the issue.

\section{Statements of the results}
\label{sec:results}

The inputs are specified in Definition~\ref{def:inputconsistency}.
Consistency means the existence of a GPT completion as in
Definition~\ref{def:causalconsistencyA}. Both results hold with local dimension $10$, and use the
classical unit $u_{\mathrm{cl}}^{(10)}$ for each type. 

\begin{theorem}[Unrestricted supply]
\label{thm:unrestricted}
For two system types $A,B$ of local dimension $10$ with
unrestricted supply, it is undecidable whether an input is consistent
when it consists of one rational preparation and one rational binary
measurement on type $A$, and five rational bipartite preparations and
one rational binary bipartite measurement on $AB$.
Every inconsistent instance produced by the reduction has a negative
causal witness using at most two systems of type $A$ and one of type $B$
at any time.
\end{theorem}

\begin{theorem}[Limited supply]
\label{thm:three}
For three reusable elementary systems $A,B,C$ of local dimension
$10$, it is undecidable whether an input is consistent when it
consists of one rational preparation and one rational binary
measurement on $A$, six rational bipartite preparations and two
rational binary bipartite measurements. Five bipartite preparations
are on $CB$ and one is on $AB$. There is one binary measurement
on each of $AB$ and $CB$.
\end{theorem}

Both reductions satisfy the promise that the local operations
on $A$ and the bipartite data each admit a GPT completion when
supplied on their own with the same system types, units and supply
condition. It is undecidable whether they admit a common completion
even under this promise.

The fact that the negative witnesses only involve three systems does not
restrict the positive assertions. In a consistent unrestricted instance,
the completion assigns a GPT to every finite collection of instances,
and experiments with arbitrarily many systems must all have nonnegative
weights.

\section{Common constructions}
\label{sec:construction}

\subsection{The matrix condition}

A column-stochastic matrix has nonnegative
entries and column sums equal one. It maps probability vectors to probability
vectors. A doubly stochastic matrix also has row sums one. 

Let $M_1,\ldots,M_\ell$ be rational doubly stochastic $d\times d$ matrices. For a word $w=i_1\cdots i_m$, write $M_w=M_{i_m}\cdots M_{i_1}$, with $M_\varnothing=I_d$. 

We use the following form of the probabilistic-automaton cutpoint
problem  

\begin{theorem}[Probabilistic-automaton cutpoint
problem]
\label{thm:Rote}
Given five rational doubly stochastic $9\times9$ matrices
$M_1,\ldots,M_5$ and distinct standard basis vectors $q,F$, it is
undecidable whether
\begin{equation}
 F^\top M_wq\leq\frac19\qquad\text{for every word }w.
 \label{eq:rote}
\end{equation}
Note that the empty word satisfies this inequality  because $F^\top q=0$.
\end{theorem}

This construction  follows from 
Claus's reduction \cite[Theorem~6(iii)]{Claus81}
as updated by Rote \cite[Theorem~5 and Sec.~8.1.3]{Rote24}.
The later result uses doubly stochastic matrices and distinct initial and accepting
basis vectors. Transposing its row transition matrices gives our
column-vector convention and reverses the order of factors in the
product.

\subsection{Padding and the exceptional effect}
\label{sec:padding}

For ease of reading, we keep the
number of doubly stochastic matrices $M_i$ to be a parameter $\ell$, their dimension to be a parameter $d\geq2$. We later specialise to $\ell=5$ and $d=9$ using Theorem \ref{thm:Rote}.

Throughout the construction we set 
\begin{equation}
\lambda=1/d .
\end{equation}
 The \emph{cutpoint condition} is
\begin{equation}
 F^\top M_wq\leq\lambda\qquad\text{for every word }w ;
 \label{eq:cutpoint}
\end{equation}
it coincides with Eq.~\eqref{eq:rote} when $\ell=5$ and $d=9$.

Relabelling coordinates, we choose the two standard basis vectors
in the cutpoint problem to be $q=b_1^{(d)}$ and $F=b_2^{(d)}$. 

We now embed the above $d$ dimensional matrix problem in a 
\begin{equation}
N=d+1
\end{equation}
dimensional space.

Write
\begin{align}
 K_i&=M_i\oplus1 , \nonumber\\
 \widehat q&=b_1^{(N)}, \nonumber\\
 \widehat F&=b_2^{(N)}.
 \label{eq:padding}
\end{align}
The purpose of this
particular padding is to obtain simultaneously
\begin{equation}
 \frac1{N-1}=\lambda,\qquad \frac1N<\lambda
 \label{eq:dimension-gap}
\end{equation}
which will both be used below.

The additional coordinate is isolated under each $K_i$, initially
unoccupied, and has accepting weight zero. Consequently
\begin{equation}
 \widehat F^\top K_w\widehat q=F^\top M_wq,
 \qquad u_{\mathrm{cl}}^\top K_i=u_{\mathrm{cl}}^\top,\qquad K_iu_{\mathrm{cl}}=u_{\mathrm{cl}}.
 \label{eq:preservation}
\end{equation}

For a probability vector $x\in\mathbb R_+^N$, with $u_{\mathrm{cl}}^\top x=1$, we call
\begin{equation}
\|x\|_\infty\leq\lambda
\label{Eq:coordinatebound}
\end{equation}
the \emph{coordinate bound}. It will play a central role in what follows.

We denote the set of probability vectors satisfying the coordinate bound by
\begin{equation}
 \mathcal S_\lambda=\{x\in\mathbb R_+^N:u_{\mathrm{cl}}^\top x=1,
 \|x\|_\infty\leq\lambda\},
 \label{eq:bounded-set}
\end{equation}

\begin{definition}[Local resource data]
\label{def:localstateeffect}  
The supplied local preparation is $\widehat q$. 
The supplied local measurement is $\{e_F, u_{\mathrm{cl}} - e_F\}$ where
 we define the \emph{exceptional effect}
\begin{equation}
 e_F=\lambda u_{\mathrm{cl}}-\widehat F.
 \label{eq:exceptionaleffect}
\end{equation}
\end{definition}

For a probability vector $x$, the two outcome weights
of the measurement $\{e_F, u_{\mathrm{cl}} - e_F\}$
can be written as
\begin{align}
 e_F^\top x &= \lambda-x_2,\nonumber\\
 (u_{\mathrm{cl}}-e_F)^\top x &= 1-\lambda+x_2.
 \label{eq:coordinate-test}
\end{align}
 Both expressions are nonnegative for all probability vectors satisfying $x\in\mathcal S_\lambda$.

\subsection{Bipartite resource states and effects}
\label{sec:bipartite}

The two factors of a bipartite resource play different roles.
We call the row system $X$ \emph{even} and the column system $Y$
\emph{odd}.

For any doubly stochastic $N\times N$ matrix $T$, define the corresponding \emph{resource state} as
\begin{equation}
 \omega_T^{XY}=\frac1N\sum_{a,b=1}^N
 T_{ab}\,b_a^X\otimes b_b^Y.
 \label{eq:resource}
\end{equation}

\begin{definition}[Bipartite resource data]
\label{def:bipartiteGPT}  
For any finite set $\{T_i\}$ of doubly stochastic $N\times N$ matrices, define the following candidate bipartite preparations and measurement. The allowed primitive preparations are the resource states in
\begin{equation}
\mathcal S_{\mathrm{res}}^{XY} = \conv \{   \omega_{T_i}^{XY} \},
\end{equation}
the unit is $u_{\mathrm{cl}}^X\otimes u_{\mathrm{cl}}^Y = \sum_{a,b=1}^N   b_a^X\otimes b_{b}^Y$, and there is a single
 measurement 
 \begin{equation}
 M^{XY}= \{ e_0^{XY}, e_1^{XY}\}
 \label{Eq:MstMXY}
 \end{equation}
   with two outcomes:
\begin{align}
e_0^{XY}& =\sum_{a=1}^N b_a^X\otimes b_a^Y,
 &e_1^{XY}&=u_{\mathrm{cl}}^X\otimes u_{\mathrm{cl}}^Y-e_0^{XY}.
 \label{eq:binary-measurement}
\end{align}
We call these the \emph{equality} and \emph{inequality} outcomes since
on a joint probability distribution they give the probabilities
that the two classical labels agree or differ.
\end{definition}

\begin{lemma}
\label{Lemma:constmultdata}
The preparations and measurement in Definition~\ref{def:bipartiteGPT}
are valid in the full classical composite GPT. The marginals of
$\omega_T^{XY}$ are the uniform states $\omega_0^X$ and $\omega_0^Y$.
\end{lemma}

\begin{proof}
The preparation generators are normalised since the $T_i$ are stochastic:
\begin{equation}
(u_{\mathrm{cl}}^X\otimes u_{\mathrm{cl}}^Y )^\top  \omega_{T_i}^{XY}  = \frac1N\sum_{a,b=1}^N
 T_{ab} = 1 .
\end{equation}

The matrices corresponding to the preparation generators $\omega_{T_i}^{XY} $
only have nonnegative entries. The two marginals are the uniform states
because the row and column sums of $T_i$ are one.

The matrices corresponding to the effects $e_0^{XY}$ and $e_1^{XY}$ are
\begin{equation}
 H_0=I_N,\qquad H_1=uu^\top-I_N, 
 \label{eq:measurementmatrices}
\end{equation}
and therefore only have nonnegative entries.

Since both states and effects only have nonnegative entries, the positivity $(e_j^{XY})^\top  \omega^{XY} \geq 0$ is ensured for all effects,
all states in $\mathcal S_{\mathrm{res}}^{XY} $, and all states which are bipartite probability distributions.

Finally the measurement effects sum to the unit.
\end{proof}

The following contraction has the form of a postselected
teleportation protocol \cite{BBCJPW93,BBLW12}. The resource matrix
determines the map on the transferred state.

\begin{lemma}[Elementary contraction]
\label{lem:step}
Let $x$ be a probability vector on an even system $X'$.
Prepare the bipartite resource state $\omega_T^{XY}$ on distinct systems $X,Y$, both distinct from the input system $X\!\,{}^\prime$.  Apply the bipartite resource measurement 
$M^{YX'}$ on systems $Y, X'$. 
Outcome $s$ of the measurement gives the subnormalised state
\begin{equation}
 \widetilde\omega_s^{X}=\frac1N TH_sx.
 \label{eq:teleportation}
\end{equation}
Equality ($s=0$) has weight $1/N$ and normalised output $Tx$. Inequality ($s=1$) has
weight $(N-1)/N$ and normalised output $TRx$, where
\begin{equation}
 R=\frac{u_{\mathrm{cl}}u_{\mathrm{cl}}^\top-I_N}{N-1},\qquad
 Rx=\frac{u_{\mathrm{cl}}-x}{N-1}.
 \label{eq:reset}
\end{equation}
\end{lemma}
\begin{proof}
The input $x$ satisfies $x \geq 0$, $u_{\mathrm{cl}}^\top x=1$.
The matrix $H_s$ has its row index on $Y$ and its column index on
$X'$. Contracting the input $x$ with the measurement effect gives
$H_sx$ on $Y$. Contracting the remaining index with the resource state
gives $TH_sx/N$ on $X$, as in Eq.~\eqref{eq:teleportation}.

Since $H_0x=x$, $H_1x=(N-1)Rx$, and
$u_{\mathrm{cl}}^\top T=u_{\mathrm{cl}}^\top$, we obtain the stated output weights and normalised output states.
\end{proof}

\begin{figure}[htbp]
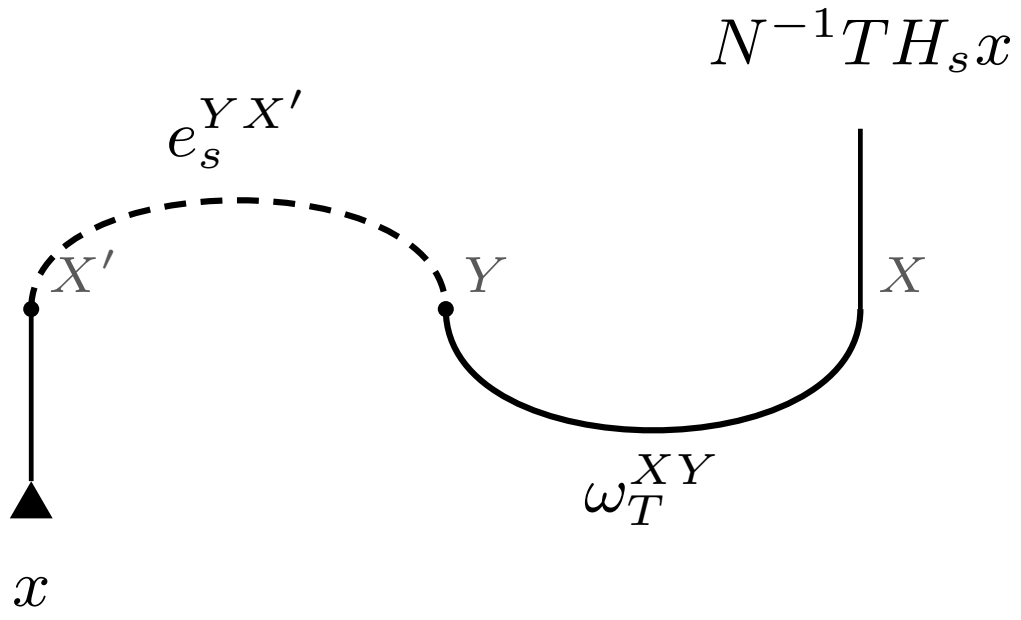

 \centering\resizebox{0.8\linewidth}{!}{\GPTElementaryFigure}
 \caption{\label{fig:elementary}Elementary contraction. The local input
 $x$ on $X'$ and the bipartite state $\omega_T^{XY}$ are contracted
 with the selected outcome $e_s^{YX'}$ on $Y,X'$. The output
 on $X$ is subnormalised. Forward steps use $T=K_i$ and return steps
 in the limited-supply protocol use $T=I_N$. }
\end{figure}

Figure~\ref{fig:elementary} illustrates the contraction for either
measurement outcome.

\begin{lemma}[Coordinate bound]
\label{lem:coordinate-bound}
For a probability vector $x$, $T$ a doubly stochastic matrix, and $R$ given by Eq. \eqref{eq:reset}, we have that
$Tx$ and $Rx$ are probability vectors, and 
\begin{equation}
 \|Tx\|_\infty\leq\|x\|_\infty,\qquad
 \|Rx\|_\infty\leq\frac1{N-1}=\lambda.
 \label{eq:coordinate-bounds}
\end{equation}
Hence $T$ preserves
$\mathcal S_\lambda$, while $R$ maps the entire simplex into $\mathcal S_\lambda$.
\end{lemma}

\begin{proof}
The input $x$ satisfies $x \geq 0$, $u_{\mathrm{cl}}^\top x=1$.
Each coordinate of $Tx$ is a convex combination of the coordinates of
$x$, since the rows of $T$ sum to one. Hence $Tx \geq 0$ and $ \|Tx\|_\infty\leq\|x\|_\infty$.
The column sums of $T$ give the normalisation condition
$u_{\mathrm{cl}}^\top Tx=u_{\mathrm{cl}}^\top x=1$. 

Also $(Rx)_a=(1-x_a)/(N-1)$ is nonnegative
and at most $1/(N-1)$, 
$u_{\mathrm{cl}}^\top Rx=(N-u_{\mathrm{cl}}^\top x)/(N-1)=1$. 
\end{proof}

\subsection{Restricting or Expanding GPTs}

Below we will start from classical theory, and construct new single-system GPTs by restricting, or on the contrary enlarging state and effect spaces.
The following three lemmas give requirements needed to check that such constructions yield new GPTs. Here $S=C(\mathcal S)$ and $E=C(\mathcal E)$ denote the state and effect cones, and the ambient spaces and the unit are kept fixed.

\begin{lemma}[Restriction of state and effect cones]
\label{lem:restriction}
Let $(S,E,u)$ be a single-system GPT on $V$.
Let $S'\subseteq S$ and $E'\subseteq E$ be closed convex cones.
If $S'$ spans $V$ and $u\in\operatorname{int}E'$, then
$(S',E',u)$ is a single-system GPT.
\end{lemma}
\begin{proof}
Both cones are pointed because they are contained in pointed
cones. The state cone $S'$ is generating by assumption, and the effect
cone is generating because it has nonempty interior. Thus both are
proper. Mutual positivity follows from the inclusions. The unit
remains strictly positive on nonzero states in $S'$ and is interior
to $E'$. Defining normalised states, physical effects, and measurements
as in Definition~\ref{def:single-system-gpt} gives the asserted GPT.
\end{proof}

When extending a state or effect cone by adjoining generators, it
suffices to check positivity of the new generators against the unchanged
cone. This is expressed in the following two lemmas. 

\begin{lemma}[Extension of the state cone]
\label{lem:state-extension}
Let $(S,E,u)$ be a single-system GPT on $V$.
Let $S''\subseteq V$  be a closed convex cone containing $S$: $S\subseteq S''$.
If $e^\top x\geq0$ for every $e\in E$ and $x\in S''$, then
$(S'',E,u)$ is a single-system GPT.
\end{lemma}
\begin{proof}
The cone $S''$ is generating because it contains $S$.
If $x,-x\in S''$, positivity gives $e^\top x=0$ for every
$e\in E$. Since $E$ spans $V^*$, this implies $x=0$.
Thus $S''$ is pointed and hence proper. The effect cone is unchanged,
so $u\in\operatorname{int}E$. To see that $u$ is strictly positive
on $S''\setminus\{0\}$, suppose $u^\top x=0$. For every
$f\in V^*$, the interior condition gives $u\pm\delta f\in E$
for sufficiently small $\delta>0$. 
The positivity condition $(u \pm \delta f)^\top x \geq 0$
 then implies
$f^\top x=0$, and hence $x=0$. The remaining requirements follow
from Definition~\ref{def:single-system-gpt}.
\end{proof}

\begin{lemma}[Extension of the effect cone]
\label{lem:effect-extension}
Let $(S,E,u)$ be a single-system GPT on $V$.
Let $E''\subseteq V^*$ be a closed convex cone containing $E$: $E\subseteq E''$.
If $e^\top x\geq0$ for every $e\in E''$ and $x\in S$, then
$(S,E'',u)$ is a single-system GPT.
\end{lemma}
\begin{proof}
The cone $E''$ is generating because it contains $E$.
If $e,-e\in E''$, positivity gives $e^\top x=0$ for every
$x\in S$. Since $S$ spans $V$, this implies $e=0$.
Thus $E''$ is pointed and hence proper. The inclusion also gives
$u\in\operatorname{int}E''$. The state cone and its normalisation
are unchanged, and mutual positivity holds by assumption.
The remaining requirements follow from
Definition~\ref{def:single-system-gpt}.
\end{proof}

\subsection{Auxiliary local GPTs}

Choose
\begin{equation}
\epsilon=\frac1{4N(N-1)}
 \label{eq:epsilon}
\end{equation}
and define the following two auxiliary local GPTs.

\begin{definition}[Ordinary and exceptional local GPTs]
\label{def:localGPT-B}  In $N$ dimensional space,
define ordinary state and effect generators by
\begin{align}
 s_j^\pm&=\omega_0\pm\epsilon(b_j-b_N),&&1\leq j<N,
 \label{eq:localstates}\\
 h_j^\pm&=\tfrac12u_{\mathrm{cl}}\pm\epsilon b_j,&&1\leq j\leq N,
 \label{eq:localeffects}\\
 \mathcal S_*&=\conv\{s_j^\pm:1\leq j<N\},&&\nonumber\\
 C(\mathcal E_*)&=\cone\{h_j^\pm:1\leq j\leq N\}.&&
 \label{eq:ordinary}
\end{align}

Define the ordinary local GPT $\mathsf G_{\mathrm{ord}}=(C(\mathcal S_{\mathrm{ord}}),C(\mathcal E_{\mathrm{ord}}),u_{\mathrm{cl}})$ by 
\begin{align}
\mathcal S_{\mathrm{ord}}&=\mathcal S_* , \nonumber\\
C(\mathcal E_{\mathrm{ord}})&=C(\mathcal E_*).
\end{align}

Define the exceptional local GPT $\mathsf G_{\mathrm{exc}}=(C(\mathcal S_{\mathrm{exc}}),C(\mathcal E_{\mathrm{exc}}),u_{\mathrm{cl}})$ by adding the initial local data of Definition \ref{def:localstateeffect}:
\begin{align}
 \mathcal S_{\mathrm{exc}}&=\conv(\mathcal S_{\mathrm{ord}}\cup\{\widehat q\}),
 \label{eq:localAstate}\\
 C(\mathcal E_{\mathrm{exc}})&=\cone\bigl(C(\mathcal E_{\mathrm{ord}}) 
 \cup\{e_F,u_{\mathrm{cl}}-e_F\}\bigr).
 \label{eq:localAeffect}
\end{align}

State cones are generated by
these normalised polytopes. Physical effects are defined by
Eq.~\eqref{eq:physical}.
\end{definition}

\begin{lemma}[Local consistency and endpoint bounds]
\label{lem:locals}
The two theories in Definition~\ref{def:localGPT-B} are full-dimensional rational polyhedral local GPTs.
For every $x\in\mathcal S_*$ and every nonzero
$h\in C(\mathcal E_*)$,
\begin{equation}
 x,h\geq0,\qquad
 \|x\|_\infty<\lambda,\qquad
 \left\|\frac{h}{u_{\mathrm{cl}}^\top h}\right\|_\infty<\lambda.
 \label{eq:endpoint-bounds}
\end{equation}
\end{lemma}
(Dividing an effect vector by $u_{\mathrm{cl}}^\top h$ in
Eq.~\eqref{eq:endpoint-bounds} is only an algebraic device. It does not identify the effect with an allowed state).

\begin{proof}
We verify the state and effect bounds first, and then check the local GPT axioms.

\emph{State endpoint bound.} Each $s_j^\pm$ has unit weight.
Since
\[
0<\epsilon=\frac1{4N(N-1)}<\frac1N,
\qquad \frac1N+\epsilon<\frac1{N-1}=\lambda,
\]
  every coordinate of $s_j^\pm$  lies between $1/N-\epsilon$ and $1/N+\epsilon$. 
Thus the states $s_j^\pm$ are strictly positive and satisfy the  coordinate bound in Eq. \eqref{eq:endpoint-bounds}. Convex combinations preserve both properties.

\emph{Effect endpoint bound.} The generators $h_j^\pm$ are strictly positive. For either sign the generators satisfy
\[
\left\|\frac{h_j^\pm}{u_{\mathrm{cl}}^\top h_j^\pm}\right\|_\infty
\leq\frac{1/2+\epsilon}{N/2-\epsilon}
<\frac1{N-1}=\lambda,
\]
where the strict inequality is equivalent to $N\epsilon<1/2$, which holds for the chosen $\epsilon$. 

For    every nonzero
$h\in C(\mathcal E_*)$, we can write $h=\sum_{j,\pm}a_j^\pm h_j^\pm\ne0$, with $a_j^\pm\geq0$. Then
\[
\frac{h}{u_{\mathrm{cl}}^\top h}
=\sum_{j,\pm}\frac{a_j^\pm u_{\mathrm{cl}}^\top h_j^\pm}{u_{\mathrm{cl}}^\top h}
\frac{h_j^\pm}{u_{\mathrm{cl}}^\top h_j^\pm}.
\]
The coefficients $\frac{a_j^\pm u_{\mathrm{cl}}^\top h_j^\pm}{u_{\mathrm{cl}}^\top h}$ are nonnegative and sum to one. 
Hence
\[
\left\| \frac{h}{u_{\mathrm{cl}}^\top h} \right\|_\infty \leq \max_{j, \pm} 
\left\| \frac{h_j^\pm}{u_{\mathrm{cl}}^\top h_j^\pm}\right \|_\infty <\lambda.
\]
This proves the effect bound in Eq.~\eqref{eq:endpoint-bounds}.

\emph{Geometric properties.} The differences $s_j^+-s_j^-=2\epsilon(b_j-b_N)$ span
$u_{\mathrm{cl}}^\top x=0$, so $\mathcal S_*$ has affine dimension $N-1$.
Both $\mathcal S_*$ and $\conv(\mathcal S_*\cup\{\widehat q\})$
are compact normalised polytopes whose conic hulls are closed and generating.

The ordinary effect cone is finitely generated, hence closed.
The convex hull of $h_j^\pm=u_{\mathrm{cl}}/2\pm\epsilon b_j$
contains a neighbourhood of $u_{\mathrm{cl}}/2$, so
$u_{\mathrm{cl}}\in\operatorname{int}C(\mathcal E_*)$.

\emph{Local consistency.} The ordinary state and effect cones are
contained in the corresponding classical cones. These inclusions and the preceding geometric
properties allow us to apply
Lemma~\ref{lem:restriction} which proves that $\mathsf G_{\mathrm{ord}}$ is a GPT.

For $\mathsf G_{\mathrm{exc}}$, first retain the ordinary effect cone
and enlarge the normalised state space to
$\conv(\mathcal S_*\cup\{\widehat q\})$.
Every ordinary effect is nonnegative componentwise, so it pairs
nonnegatively with $\widehat q$. The enlarged state cone is finitely
generated; hence Lemma~\ref{lem:state-extension} shows that this
intermediate theory is a GPT.

The endpoint bound Eq. \eqref{eq:endpoint-bounds} implies that $\mathcal S_*\subseteq\mathcal S_\lambda$;
therefore Eq.~\eqref{eq:coordinate-test} already establishes positivity
of the exceptional effects on $\mathcal S_*$. On the added state,
\[
 e_F^\top\widehat q=\lambda>0,
 \qquad (u_{\mathrm{cl}}-e_F)^\top\widehat q=1-\lambda>0,
\]
because $q$ and $F$ are distinct basis vectors. Positivity
extends to the whole state cone, so we can apply
Lemma~\ref{lem:effect-extension} thereby showing that  $\mathsf G_{\mathrm{exc}}$ is a GPT.

The identities $h_j^++h_j^-=u_{\mathrm{cl}}$ and
$e_F+(u_{\mathrm{cl}}-e_F)=u_{\mathrm{cl}}$ make these pairs physical binary
measurements in the corresponding GPTs. 

All cones have rational finite
generating sets. Their normalised state sections and physical effect
intervals are bounded rational polyhedra, which completes the proof.
\end{proof}

Note that the ordinary state and effect cones are contained in the
exceptional cones, with the same unit. Thus every ordinary local
preparation and measurement is also available in the exceptional
GPT.

\section{Unrestricted supply}
\label{sec:implementations}
\label{sec:unrestricted-candidate}

We now assemble the preceding ingredients into specific candidates.
The term candidate refers to the supplied data. Consistency asks
whether the candidate admits a GPT completion. We first complete the
unrestricted-supply argument, then use it as the basis for the limited
supply case.

\subsection{Definition of the candidate}

\begin{definition}[Candidate $\mathsf U$]
\label{def:U}
Given the matrices $K_i$  and vectors $\widehat q$, 
$ \widehat F$ of Eq. \eqref{eq:padding}, candidate $\mathsf U$
has the following data.
\begin{enumerate}
\item There are two system types $A,B$, each with vector space
$\mathbb R^N$ and unit $u_{\mathrm{cl}}$. Supply is unrestricted.
\item On type $A$ one supplies the local preparation $\widehat q$ and measurement $\{e_F,u_{\mathrm{cl}}-e_F\}$ of Definition \ref{def:localstateeffect}.

The unit discards are available on both types. No other local preparations or measurements are specified on type $B$.
\item On $AB$, the supplied bipartite preparations are the resource states of Definition~\ref{def:bipartiteGPT} with
\begin{equation}
 \omega_i^{AB}=\omega_{K_i}^{AB}\quad(1\leq i\leq\ell),
 \label{eq:unrestricted-resources}
\end{equation}
where $K_i$ is defined in Eq. \eqref{eq:padding}. In the convention of Eq.~\eqref{eq:resource}, the row index has type
$A$ and the column index type $B$. 
\item On $AB$ the supplied measurement is
$M^{AB}=\{e_0^{AB},e_1^{AB}\}$ of
Definition~\ref{def:bipartiteGPT}, Eq. \eqref{Eq:MstMXY}. It may act on any distinct instances
of the indicated types. 
\end{enumerate}
\end{definition}

Our proof will have two components. On the one hand we will show that if the cutpoint condition does not hold, then it is impossible to complete the candidates because at least one branch gives negative weight. On the other hand, if the cutpoint condition holds, then the candidates admit a completion containing the operations of the following local GPTs. We call these the \emph{auxiliary GPTs}.

\begin{definition}[Auxiliary local GPTs]
\label{def:U-aux}
On type $A$ we adjoin all the states and effects of $\mathsf G_{\mathrm{exc}}$, and on type $B$ we adjoin all the states and effects of 
$\mathsf G_{\mathrm{ord}}$, see Definition \ref{def:localGPT-B} .
\end{definition}

The bipartite data alone are valid in the full classical GPT by
Lemma~\ref{Lemma:constmultdata}.

\subsection{Classification and positivity of closed branches}
\label{sec:graphs}

\begin{figure*}[htbp]
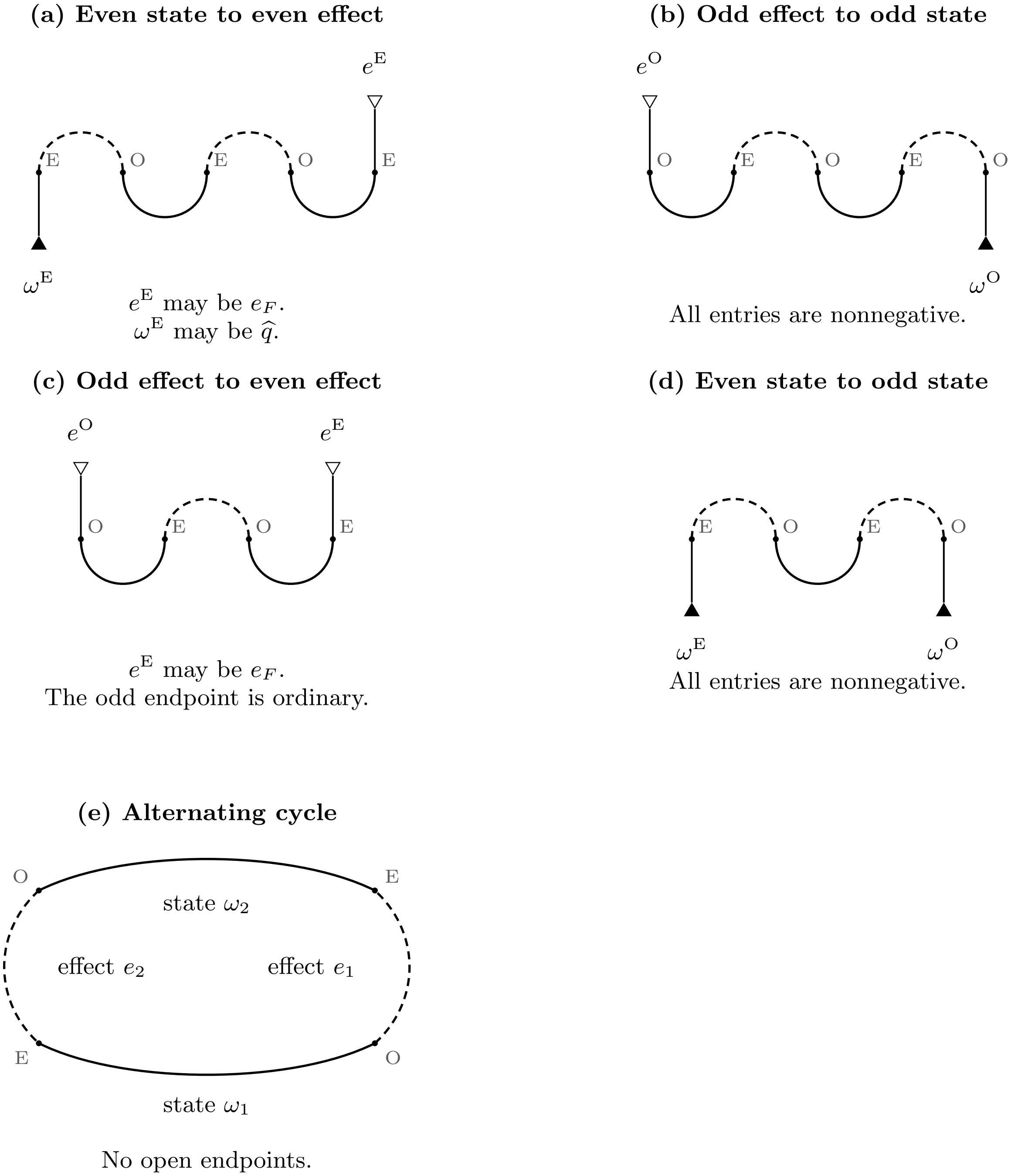

 \centering\resizebox{0.9\linewidth}{!}{\GPTClassificationFigure}
 \caption{\label{fig:classification}Connected components of the 
 closed networks for candidate theories. Dots represent contracted local indices, with even
 role E (type $A$) or odd role O (type $B$). Solid state bonds and dashed
 effect bonds alternate. The four path endpoint types are shown in
 (a)--(d); panel (e) displays two state tensors and two effect tensors joined into a closed cycle.  A cycle
 can also consist of one state and one effect joined on both legs.
 Only paths (a) and (c) can have the exceptional endpoint $e_F$, and
 no path has two such endpoints. Unrestricted supply allows every such graph.
 With limited supply the graph must admit a causal ordering that
 respects the available slots.}
\end{figure*}

Consider closed outcome branches built from the operations of
$\mathsf U$ and the auxiliary local GPTs under unrestricted supply.
Call type $A$ even and type $B$ odd, following the index roles of
Sec.~\ref{sec:bipartite}. Every bipartite tensor has one leg of each role. As we now show, this construction admits only a few different kinds of connected closed networks, see
Figure~\ref{fig:classification}.

\begin{lemma}[Classification of connected components]
\label{lem:classification}
Every connected component of a closed network of $\mathsf U$
with the auxiliary local GPTs is a path
or a cycle. A path has one of the following endpoint types:
\begin{enumerate}
\item an even state and an even effect;
\item an odd state and an odd effect;
\item an odd effect and an even effect;
\item an even state and an odd state.
\end{enumerate}
In particular, a path cannot have two exceptional effect generators
$e_F$ as endpoints.
\end{lemma}
\begin{proof}
Every local
tensor occurrence has one leg and every bipartite occurrence two.
The graph of tensor occurrences thus has degree at most two. Its
connected components are paths and cycles, with state and effect
tensors alternating because contractions join state legs to effect legs of the same system type.

Every bipartite tensor changes the even/odd role. A state--effect
path has an even number of bipartite tensors and hence the same role
at both endpoints. A state--state or effect--effect path has an odd
number and hence opposite endpoint roles. There are therefore four
endpoint types: even state--even effect, odd
state--odd effect, odd effect--even effect, or even state--odd state.
A direct local pairing is included as a path with no bipartite tensor.

Since $e_F$ occurs only at the even system $A$, no path can have two
exceptional effect endpoints.
\end{proof}

We also introduce the following candidate, which will be used as an intermediate step in the limited supply scenario.
\begin{definition}[Candidate $\mathsf U^{\mathrm{id}}$]
\label{def:Uid}
Candidate $\mathsf U^{\mathrm{id}}$ is $\mathsf U$ with the additional
preparation $\omega_{\mathrm{id}}^{AB}=\omega_{I_N}^{AB}$.
\end{definition}

The additional
preparation $\omega_{\mathrm{id}}^{AB}=\omega_{I_N}^{AB}$ in candidate  $\mathsf U^{\mathrm{id}}$ has
the same two index roles as a letter resource, so
Lemma~\ref{lem:classification} also applies to  $\mathsf U^{\mathrm{id}}$.

\begin{lemma}[Positivity of all components]
\label{lem:graphs}
If the cutpoint condition~\eqref{eq:cutpoint} holds, every closed
finite network built from the primitives and auxiliary local
GPTs of $\mathsf U$ has nonnegative weight. The same holds for
$\mathsf U^{\mathrm{id}}$ with the same auxiliary local GPTs. There
is no bound on the number of instances of a type in this assertion,
since we are in the unrestricted supply scenario.
\end{lemma}

\begin{proof}
By multilinearity it suffices to use local state generators
$s_j^\pm$ and, at $A$, $\widehat q$, and local effect generators
$h_j^\pm$ and, at $A$, $e_F,u_{\mathrm{cl}}-e_F$.
All these generators have nonnegative entries except $e_F$.
By Lemma~\ref{lem:classification}, it remains to check the following components, the full network weight being the product of the component weights.

\emph{Cycles and paths without $e_F$.} All entries of their tensors
are nonnegative. Their contractions are sums of products of nonnegative
numbers, hence nonnegative.

\emph{An even state to $e_F$.} Traverse the path from the state
endpoint. A measurement followed by a resource with matrix
$T$ acts as
\[
 \frac1N TH_0x=\frac1N Tx,\qquad
 \frac1N TH_1x=\frac{N-1}{N}TRx.
\]
Here $T=K_i$ for a letter resource and $T=I_N$ for the added identity
resource. For a probability vector $x$, the scalar factors are positive
and the normalised outputs are $Tx$ and $TRx$. There are three cases.

If the initial generator is an ordinary state $s_j^\pm$, it satisfies
the coordinate bound~\eqref{Eq:coordinatebound} by
Lemma~\ref{lem:locals}. Every step preserves this bound by
Lemma~\ref{lem:coordinate-bound}. The final pairing with $e_F$ is
therefore nonnegative by Eq.~\eqref{eq:coordinate-test}.

If the initial generator is $\widehat q$ and at least one outcome is
inequality, consider the first such outcome. Its normalised output
$TRx$ satisfies the coordinate bound~\eqref{Eq:coordinatebound},
regardless of the preceding probability vector $x$. Every subsequent
step preserves the bound, giving the same nonnegative final pairing.

If the initial generator is $\widehat q$ and every outcome is equality,
let $a$ be the number of resource occurrences and let $w$ be
the word obtained by omitting the added identity resources. Each
resource occurrence, including an identity, contributes a factor
$1/N$. The component has weight
\begin{equation}
 N^{-a}\bigl(\lambda-F^\top M_wq\bigr)\geq0
 \label{eq:generalpath}
\end{equation}
since the cutpoint condition is satisfied. This includes the empty
path, for which $F^\top q=0$.

\emph{An odd effect to $e_F$.} 
Start at the ordinary effect $h$ on the
$B$ leg, as in Fig.~\ref{fig:classification}(c). If $h=0$, the component
has weight zero. Otherwise write $h=c\,y$ with
$c=u_{\mathrm{cl}}^\top h>0$. Lemma~\ref{lem:locals} gives
$y=h/c\in\mathcal S_\lambda$.
 The first tensor on the path is a resource
state $\omega_T^{AB}$. Contracting its $B$ leg with $h$ leaves
$Th/N=(c/N)Ty$ on its $A$ leg. The vector $Ty$ is a probability vector
in $\mathcal S_\lambda$ by Lemma~\ref{lem:coordinate-bound}. From this
point on, each measurement and resource pair acts as in the
even-state case, with a step $T$ or $TR$ up to a positive scalar.
The coordinate bound therefore holds at the final pairing with $e_F$,
and the weight is nonnegative.

\end{proof}

\subsection{A causal word protocol}

\begin{lemma}[Unrestricted-supply word protocol]
\label{lem:unrestricted-protocol}
In candidate $\mathsf U$, using only the letter resources in Eq.~\eqref{eq:unrestricted-resources},
the measurement on $AB$, and the local input $\widehat q$, there is,
for every word $w$, a causal protocol whose all-equality branch leaves
the subnormalised state
$N^{-|w|}K_w\widehat q$ on an instance of type $A$. A subsequent measurement $\{e_F,u_{\mathrm{cl}}-e_F\}$ has an exceptional outcome of weight
\begin{equation}
 P_w=N^{-|w|}\bigl(\lambda-F^\top M_wq\bigr).
 \label{eq:unrestricted-witness}
\end{equation}
At most two $A$ systems and one $B$ system are present at any time.
\end{lemma}
\begin{proof}
Denote two available $A$ slots by $A_0,A_1$. If the input is on $A_0$,
prepare $\omega_i^{A_1B}$ and measure $A_0B$. By
Lemma~\ref{lem:step}, equality leaves $K_ix/N$ on $A_1$ and frees
$A_0,B$. The next letter is implemented by preparing on $A_0B$
and measuring $A_1B$. Thus each letter exchanges the occupied $A$
slot and applies its matrix, without an identity return step.
The supplied local measurement acts on type $A$, so it can be performed on either instance. Iteration gives the stated
subnormalised output, and pairing it with $e_F$ gives the outcome weight.
On any branch with an inequality outcome, discard the remaining systems
and terminate. This completes the selected branch to a finite causal
experiment without changing its weight.
\end{proof}

\begin{figure*}[htbp]
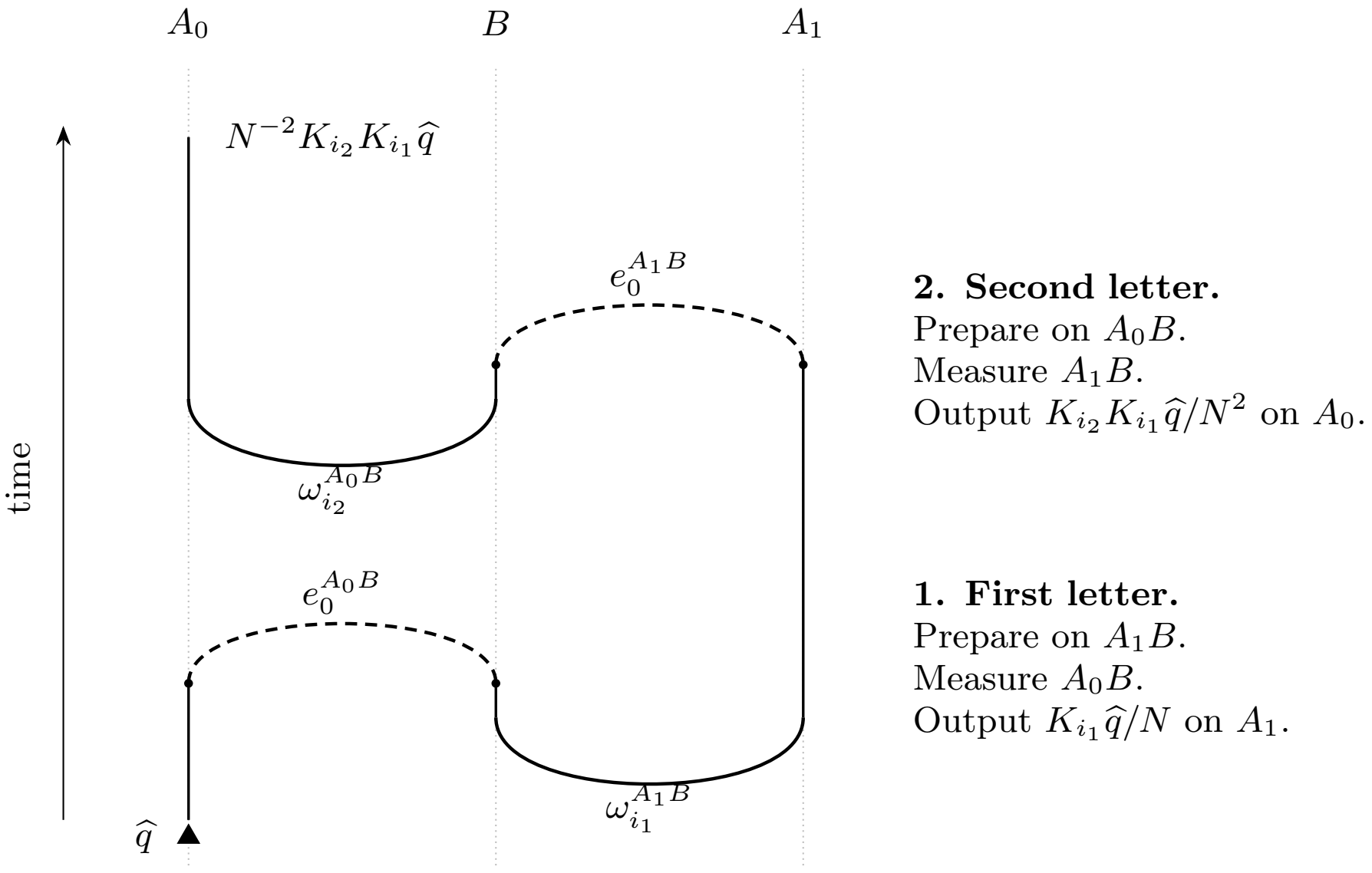

 \centering\resizebox{0.7\linewidth}{!}{\GPTUnrestrictedFigure}
 \caption{\label{fig:unrestricted} Implementing a two-letter word with unrestricted supply.
 $A_0,A_1$ are distinct instances of the same type, whereas $B$ has
 the other type. Equality outcome in the first measurement transfers the
 input from $A_0$ to $A_1$ and frees $A_0,B$ for the next resource state.
 Only three systems need
 coexist, and every step applies a letter. 
 }
\end{figure*}

Figure~\ref{fig:unrestricted} shows the use of the two $A$ instances
for two consecutive letters.

\subsection{Causal consistency of $\mathsf U$ and $\mathsf U^{\mathrm{id}}$}

\begin{proposition}[Causal  consistency of $\mathsf U$ and $\mathsf U^{\mathrm{id}}$]
\label{prop:U}
Candidates $\mathsf U$ and $\mathsf U^{\mathrm{id}}$ are causally consistent if and only if the cutpoint
condition~\eqref{eq:cutpoint} holds. If the condition holds,
$\mathsf U$ and $\mathsf U^{\mathrm{id}}$ are also causally consistent
with the auxiliary local GPTs adjoined. If the condition fails, a negative
witness uses at most two $A$ systems and one $B$ system simultaneously.
\end{proposition}

\begin{proof}
Suppose first that the cutpoint condition holds. Fix an outcome branch
of any finite causal experiment of $\mathsf U$
or $\mathsf U^{\mathrm{id}}$ with the auxiliary local GPTs adjoined.
Its weight is the contraction of a closed network of the supplied
and auxiliary tensors, hence is nonnegative by
Lemma~\ref{lem:graphs}. Random choices and coarse-graining
preserve nonnegativity. Summing over outcomes of a destructive measurement
replaces it by its product unit. Preparations have unit weight one.
Applying these identities along the finite causal protocol shows that
the total outcome weight is one, also when later choices depend on earlier
outcomes. Thus the data are causally consistent.

Conversely, if $F^\top M_wq>\lambda$ for some word $w$, the protocol of
Lemma~\ref{lem:unrestricted-protocol} followed by the exceptional local
measurement gives the negative weight in
Eq.~\eqref{eq:unrestricted-witness}. The protocol obeys the stated
three-system bound. This excludes causal consistency.
\end{proof}

\subsection{Completion under unrestricted supply}
\label{sec:completion}

Proposition \ref{prop:U} shows that when the cutpoint condition holds, $\mathsf U$ and $\mathsf U^{\mathrm{id}}$ 
with the auxiliary local GPTs adjoined are causally consistent.  We now show that when this condition holds,  they can be extended to a multipartite GPT as given in Definition \ref{Def:MultiGPT}. The idea of the proof is to take the conditional  states and effects generated by finite causal graphs, and form the closure of their finite nonnegative linear combinations.

\begin{proposition}[Completion under unrestricted supply]
\label{prop:unrestricted-completion}
Let an input have unrestricted supply. Suppose that to each system type
one can adjoin a full-dimensional single-system GPT with the specified unit
such that the input data, together with the adjoined single-system GPTs, are causally consistent.
Then the input admits a multipartite GPT
completion which also contains these local operations. The completion may enlarge the local cones.
\end{proposition}

\begin{proof}
Use the graphs of Definition~\ref{def:causalexpt} with a specified
outcome at each measurement. The branches use the supplied input operations and the adjoined local
operations. For a finite collection of systems
$\Lambda$, let $\mathcal N_S^\Lambda$ consist of the tensors obtained
by stopping a branch with exactly the systems $\Lambda$ still live.
The open legs are the outputs on $\Lambda$.
We call these \emph{open state branches}. Let $\mathcal N_E^\Lambda$
consist of the tensors of branches that take $\Lambda$ as their input
and consume all systems by the end.
We call these \emph{open effect branches}.  In this case the input legs on
$\Lambda$ are left open, and any auxiliary systems are prepared within
the branch. In both cases each tensor retains the weights of the
selected outcomes.

Define the \emph{generated cones} by
\begin{equation}
 C(\mathcal S_{\mathrm{gen}}^\Lambda)
   =\overline{\cone}(\mathcal N_S^\Lambda),
 \qquad
 C(\mathcal E_{\mathrm{gen}}^\Lambda)
   =\overline{\cone}(\mathcal N_E^\Lambda).
   \label{Eq:gencones}
\end{equation}
We show that these cones, together with the product units $u^\Lambda$
of Eq.~\eqref{eq:composite}, form a GPT completion.

A supplied preparation gives an open state branch consisting
of that preparation alone. A supplied measurement outcome gives
an open effect branch consisting of that outcome alone.
The preparations have unit weight one and the outcomes of
each measurement sum to the product unit. Each outcome is physical
because its complement is the sum of the other outcomes.

\emph{Positivity.}
Following a state branch by an effect branch on the same collection
$\Lambda$ gives a closed causal network. The
weight of the combined branch is nonnegative by causal consistency.
Bilinearity and continuity extend this positivity to the generated cones.

\emph{GPT axioms for the products of local state and effect cones.}
Let $S_{\min}^\Lambda$ and $E_{\min}^\Lambda$ be the cones generated
by products of elements of the local state and effect cones,
respectively. These are minimal tensor products of the local cones. They
are closed and pointed \cite[Corollary~6.5]{vdDdB22}, and they span
their spaces because the local cones do. State--effect pairings
of product tensors are products of nonnegative local pairings.
For each $f\in(V^\Lambda)^*$, both $u^\Lambda\pm\delta f$ belong to
$E_{\min}^\Lambda$ when $\delta>0$ is sufficiently small
\cite[Sec.~2]{Davis70}, so the product unit lies in the interior of $E_{\min}^\Lambda$.
(The cited results apply to two systems. For a larger collection,
apply them repeatedly, adding one system at a time).
Thus $S_{\min}^\Lambda$, $E_{\min}^\Lambda$ and $u^\Lambda$
form a single-system GPT on $V^\Lambda$.
The minimal cones themselves give a multipartite GPT. Products combine the local states or effects, and
conditioning products contracts the corresponding local states and effects, giving nonnegative
local pairings. These properties extend to finite nonnegative linear combinations.

\emph{GPT axioms on each collection $\Lambda$.}
The generated cones in Eq.~\eqref{Eq:gencones} contain these minimal cones:
products of normalised local states are obtained by preparing the local states independently; products of physical local effects are obtained by selecting one outcome at each local measurement.
Every element of a local cone is a nonnegative
multiple of a normalised state or a physical effect, respectively.

The generated states pair nonnegatively with the effects in $E_{\min}^\Lambda$. The generated effects also pair nonnegatively with the generated states. Starting from the minimal cones, we can therefore apply
Lemmas~\ref{lem:state-extension} and~\ref{lem:effect-extension} to
enlarge first the state cone and then the effect cone.
This gives
the GPT axioms for the generated cones in Eq.~\eqref{Eq:gencones} with the same unit.

\emph{Products and conditioning.}
Disjoint unions of the open graphs give products.
For a conditional state, follow a state branch by an effect
branch on the systems being measured, leaving the other outputs
live. For a conditional effect, use a state branch to supply some
of the inputs of an effect branch, and leave the other inputs open.
Auxiliary systems can again be assigned distinct instances.
Both operations pass to the generated cones
by multilinearity and continuity. Conditioning all the outcomes of
a measurement on a normalised state yields effects summing to the
remaining unit, so the result is a measurement. Relabelling instances
transports the cones by the corresponding tensor permutation.
Local tomography holds by the spanning property
of product effects.
\end{proof}

\subsection{Proof of Theorem 1}
\label{sec:theo1}

We can now combine the two previous results to prove Theorem~\ref{thm:unrestricted}. 

\begin{proof}[Proof of Theorem~\ref{thm:unrestricted}]
Set $d=9$ and $\ell=5$ in the cutpoint problem Eq.~\eqref{eq:rote}
and construct $\mathsf U$ at local dimension $N=10$.
There are five bipartite preparation generators and one binary
bipartite measurement.

If the cutpoint condition holds, Proposition~\ref{prop:U} gives
causal consistency with the auxiliary local GPTs adjoined and
Proposition~\ref{prop:unrestricted-completion} gives a completion.
If it fails, the negative branch in Proposition~\ref{prop:U}
excludes a completion by Lemma~\ref{lem:branch-positivity}.
Which of these holds is undecidable by Theorem \ref{thm:Rote}.

For the local data alone, the auxiliary GPTs with the minimal
tensor products of their cones give a completion. The bipartite
data alone are valid in the full classical theory. Thus the separate
consistency promise holds for every input. A violation is witnessed
with two $A$ instances and one $B$ instance.
\end{proof}

\section{Limited supply}
\label{sec:limited-candidate}

\subsection{Definition of the candidate}

\begin{definition}[Candidate $\mathsf L$]
\label{def:L}
Given the matrices $K_i$  and vectors $\widehat q$, 
$ \widehat F$ of Eq. \eqref{eq:padding}, candidate $\mathsf L$ has the following data.
\begin{enumerate}
\item There are three system types $A,B,C$, each with vector space
$\mathbb R^N$ and unit $u_{\mathrm{cl}}$. Supply is limited to one slot of each type.
\item On type $A$ one supplies the local preparation $\widehat q$ and measurement $\{e_F,u_{\mathrm{cl}}-e_F\}$ of Definition \ref{def:localstateeffect}.

The unit discards are available on all three types. No other local preparations or measurements are specified on types $B$ and $C$.

\item The supplied bipartite preparations, together with their mixtures,
are
\begin{equation}
 \omega_i^{CB}=\omega_{K_i}^{CB}\quad(1\leq i\leq\ell),
 \qquad \omega_{\mathrm{id}}^{AB}=\omega_{I_N}^{AB},
 \label{eq:letterstates}
\end{equation}
see Definition~\ref{def:bipartiteGPT}.
The row index has type $C$ or $A$, respectively, and the column index
has type $B$.

\item The supplied bipartite measurements are $M^{AB}$ and $M^{CB}$ of
Definition~\ref{def:bipartiteGPT}, with the indicated system labels.
There are no other multipartite primitives.
\end{enumerate}
\end{definition}

Both $A$ and $C$ have the even tensor role. Type $B$ has the odd
role. For the positivity proof we adjoin the local operations of
$\mathsf G_{\mathrm{exc}}$ at $A$ and $\mathsf G_{\mathrm{ord}}$ at
$B,C$. In particular, a generated
state arriving at $C$ need not belong to its starting polytope
$\mathcal S_*$. It is retained as the conditional output of the preceding
experiment, rather than introduced as a new primitive preparation.

\subsection{Positivity inherited from unrestricted supply}

\begin{lemma}[Embedding the limited candidate]
\label{lem:embedding}
Every causal experiment of $\mathsf L$ has a causal implementation in
$\mathsf U^{\mathrm{id}}$ with the same outcome weights.
This also holds when the indicated auxiliary local GPTs are
adjoined to both inputs. Consequently, causal consistency of
$\mathsf U^{\mathrm{id}}$ implies causal consistency of $\mathsf L$.
\end{lemma}
\begin{proof}
Represent the $A$ and $C$ slots of $\mathsf L$ by two distinct instances
$A_0,A_1$ of the $A$ type of $\mathsf U^{\mathrm{id}}$, and represent its $B$ slot by
an instance of type $B$. The local state space of $\mathsf G_{\mathrm{ord}}$
is contained in that of $\mathsf G_{\mathrm{exc}}$. Its effect cone is likewise
contained, with the same unit, so every ordinary physical effect and
measurement remains physical in the exceptional GPT. Thus all local
operations at $C$ are available at $A_1$.

The letter resources on $CB$ become the letter resources on $A_1B$;
the identity resource on $AB$ becomes the identity resource on $A_0B$.
The two bipartite measurements become the same type of $AB$ measurement
on the corresponding instances. The local preparation and
measurement on $A$ become the corresponding operations on $A_0$.
Follow the original temporal order,
including any choices based on earlier outcomes. No limited-supply
experiment needs more instances than are available with unrestricted
supply. Relabelling these indices changes no tensor coefficients and
hence no outcome weights.
\end{proof}

\subsection{A negative witness within the three slots}
\begin{lemma}[Limited-supply word protocol]
\label{lem:teleportation}
In candidate $\mathsf L$, starting with $\widehat q$ on $A$, there is a causal protocol with
one slot of each type $A,B,C$ whose all-equality branch for a word $w$
leaves
\begin{equation}
 \widetilde\omega_w^A=N^{-2|w|}K_w\widehat q.
 \label{eq:wordstate}
\end{equation}
Applying $e_F$ gives the outcome weight
\begin{equation}
 P_w=N^{-2|w|}\bigl(\lambda-F^\top M_wq\bigr).
 \label{eq:witness}
\end{equation}
\end{lemma}
\begin{proof}
While $A$ holds the input, prepare $\omega_i^{CB}$ on the free slots
$C,B$ and measure $AB$. Equality leaves $K_ix/N$ on $C$ and frees
$A,B$. Prepare $\omega_{\mathrm{id}}^{AB}$ and measure $CB$. Equality
returns $K_ix/N^2$ to $A$ and frees $B,C$. Lemma~\ref{lem:step}
gives both contractions. Each round restores the same availability
pattern. Iteration and Eq.~\eqref{eq:preservation} give the formulas.
The final measurement $\{e_F,u_{\mathrm{cl}}-e_F\}$ is physical by
Lemma~\ref{lem:locals}. On a branch with an inequality outcome, discard
the remaining systems and terminate. Thus the all-equality branch belongs
to a complete finite causal experiment.
\end{proof}

\begin{figure*}[htbp]
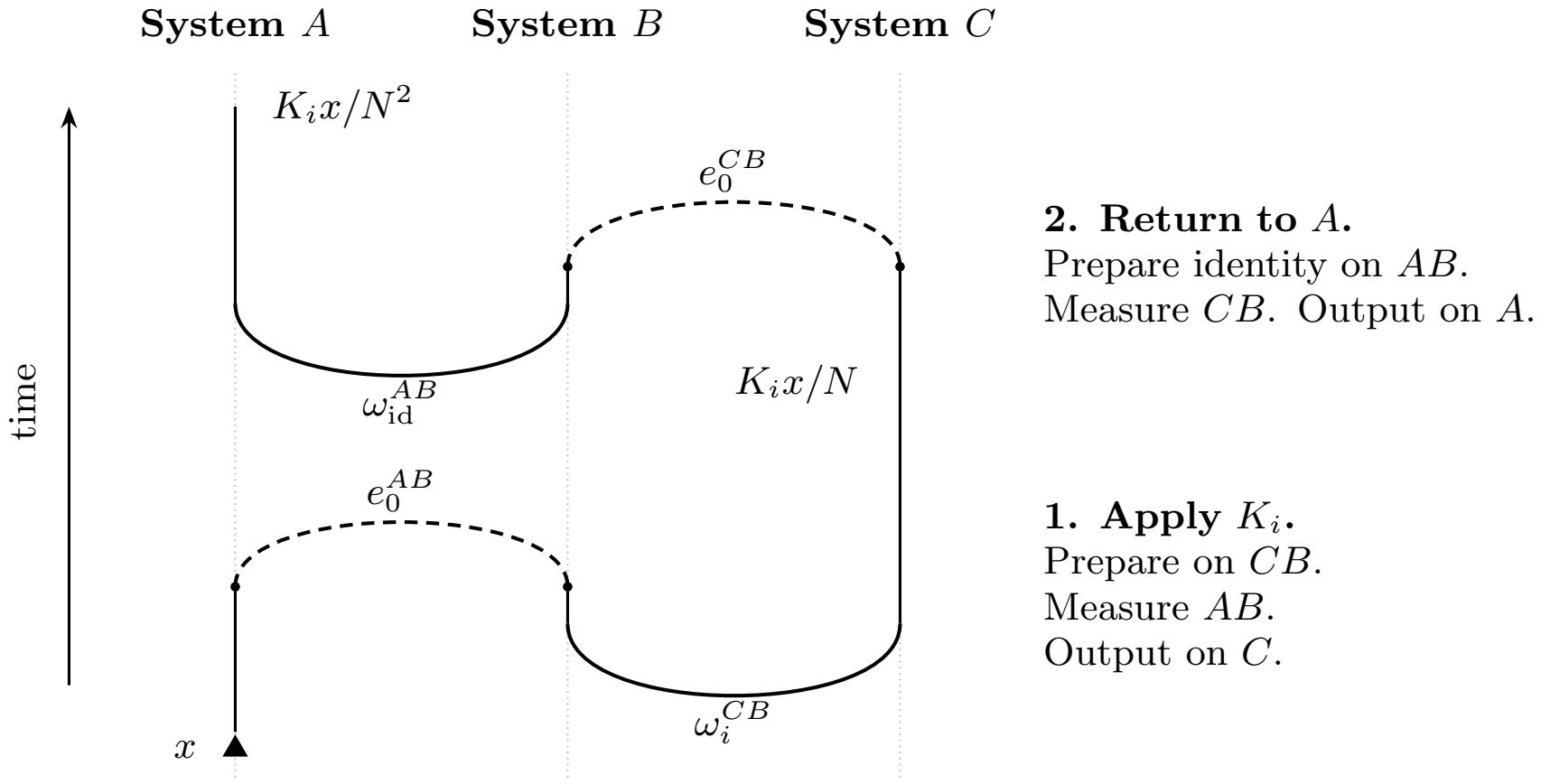

 \centering\resizebox{0.70\linewidth}{!}{\GPTReuseFigure}
 \caption{\label{fig:reuse}One forward-and-return round with limited
 supply. Time runs upwards. Dotted tracks locate the three slots.
 Only solid wire segments represent occupied systems. A cup prepares
 on two free slots and a cap consumes the measured systems. All
 outcomes shown are equality outcomes. The state returns to $A$ with
 $B,C$ free again, so the round can be repeated.}
\end{figure*}

Figure~\ref{fig:reuse} shows the slot occupancy over one
forward-and-return round.

\subsection{Causal consistency of $\mathsf L$}

\begin{proposition}[Causal consistency of $\mathsf L$]
\label{prop:L}
Candidate $\mathsf L$ is causally consistent if and only if the cutpoint
condition~\eqref{eq:cutpoint} holds. When the condition holds,
causal consistency persists after adjoining the auxiliary local
GPTs.
\end{proposition}
\begin{proof}
If the cutpoint condition holds, Proposition~\ref{prop:U}
gives causal consistency of $\mathsf U^{\mathrm{id}}$ with its
auxiliary local GPTs, whereupon Lemma~\ref{lem:embedding} gives causal
consistency of $\mathsf L$ with its auxiliary local GPTs.
If the cutpoint condition fails, the limited-supply
protocol of Lemma~\ref{lem:teleportation} gives the negative outcome
weight in Eq.~\eqref{eq:witness}. This proves both directions.
\end{proof}

\subsection{Completion of $\mathsf L$}

\begin{proposition}[Completion of $\mathsf L$]
\label{prop:limited-completion}
Every causally consistent instance of $\mathsf L$ admits a
limited-supply GPT completion.
\end{proposition}

\begin{proof}
If $\mathsf L$ is causally consistent, Proposition~\ref{prop:L}
implies  the cutpoint condition~\eqref{eq:cutpoint}. Thus, by Proposition~\ref{prop:U},
$\mathsf U^{\mathrm{id}}$ is causally consistent with the auxiliary
local GPTs adjoined.
Proposition~\ref{prop:unrestricted-completion} gives a completion
of the enlarged input.

Use the slot identification of Lemma~\ref{lem:embedding}. Represent
$A$ and $C$ by distinct instances $A_0,A_1$ of type $A$, and
represent $B$ by an instance of type $B$. On each subset of the
three slots, use the cones and unit of the corresponding collection
in the unrestricted completion. These cones contain the supplied
tensors of $\mathsf L$ under the identification. They inherit
closure under products and conditioning on the allowed collections.
This gives the required limited-supply completion.
\end{proof}

\subsection{Proof of Theorem~\ref{thm:three}}

\begin{proof}[Proof of Theorem~\ref{thm:three}]
Set $d=9$ and $\ell=5$ in the cutpoint problem~\eqref{eq:rote}
and construct $\mathsf L$ at local dimension $N=10$.
There are six bipartite
preparation generators and two binary bipartite measurements.

When the cutpoint condition holds,
Propositions~\ref{prop:L} and~\ref{prop:limited-completion} give a
completion.

For every input produced by the reduction, the local operations and bipartite data are separately consistent,
using the product completion of the auxiliary local GPTs and
the full classical theory, respectively.

When the cutpoint condition fails, the
negative branch in Proposition~\ref{prop:L} excludes a completion
by Lemma~\ref{lem:branch-positivity}.

Whether the cutpoint condition holds is undecidable by Theorem  \ref{thm:Rote}.
\end{proof}

\section{Bipartite inputs}
\label{sec:withoutlocals}

The local initial state and local final test (point 2 in the candidate definitions) can also be supplied through two
bipartite operations on $AB$.

The \emph{anchor preparation} is
\begin{equation}
 \rho_{\mathrm{anc}}^{AB}=\widehat q^A\otimes\omega_0^B,
 \qquad \omega_0^B=u_{\mathrm{cl}}^B/N.
 \label{eq:anchorstate}
\end{equation}
Its unit weight is one. The \emph{anchor measurement} consists of two effects
\begin{align}
 g_0^{AB}&=e_F^A\otimes u_{\mathrm{cl}}^B,\nonumber\\
 g_1^{AB}&=(u_{\mathrm{cl}}^A-e_F^A)\otimes u_{\mathrm{cl}}^B,
 \label{eq:anchormeasurement}
\end{align}
which sum to the unit on $AB$.

\begin{corollary}[Consistency of bipartite inputs]
\label{cor:bipartite-inputs}
With unrestricted supply and two system types of local
dimension $10$, consistency is undecidable for six rational
bipartite preparations and two rational binary bipartite
measurements. With limited supply and three reusable systems of
local dimension $10$, it is undecidable for seven rational bipartite
preparations and three rational binary bipartite measurements.
In both cases the only supplied local effects are the unit discards.
\end{corollary}

\begin{proof}
In each of $\mathsf U$ and $\mathsf L$, replace the local
preparation and test on $A$ by the two operations in
Eqs.~\eqref{eq:anchorstate} and~\eqref{eq:anchormeasurement}.

Any completion of the original input contains $\omega_0^B$ as
the $B$ marginal of a letter resource. By product closure it
therefore contains the two bipartite operations Eqs.~\eqref{eq:anchorstate} and~\eqref{eq:anchormeasurement}. 

Conversely, in
a completion of the new input, discarding $B$ from the anchor
preparation leaves $\widehat q$ on $A$. Inserting a normalised
state on $B$ into the anchor measurement leaves the local test
$\{e_F,u_{\mathrm{cl}}^A-e_F\}$ by conditioning. Hence a completion
of either input is a completion of the other. Theorem~\ref{thm:unrestricted}
and Theorem~\ref{thm:three} then give the result with one additional
bipartite preparation and one additional binary bipartite measurement
in each case.
\end{proof}

\section{Discussion}

The present work extends the results of \cite{Massar26}, where we
showed that, in general, it is undecidable whether specified
discrete-time dynamics or specified entangled states and effects can
be added consistently to a GPT. The result for entangled states and
effects used an infinite chain of systems. Here we show that consistency
is still undecidable when at most three systems are present at once.
Reusing the slots lets us test words of arbitrary length.

In standard quantum theory and classical probability theory, one can
check directly whether a proposed preparation or measurement belongs
to the theory. The usual composition rules then guarantee nonnegative
outcome weights. For general GPT data, an inconsistency can first show
up after a long sequence of operations. In our construction, these
sequences encode the cutpoint problem for probabilistic automata.

The obstruction persists under both supply conditions, including
when the local preparation and measurement are replaced by bipartite
operations. 

Our negative witnesses need three slots. The third slot
lets us prepare a fresh pair while keeping the state from the previous
step, so we can repeat the transfer.

A natural question is whether some families of GPTs
admit simple checks on the supplied states and operations that
guarantee positivity under repeated composition.

\begin{acknowledgments} 
This research was supported in part by Perimeter Institute for Theoretical Physics. Research at Perimeter Institute is supported by the Government of Canada through the Department of Innovation, Science, and Economic Development, and by the Province of Ontario through the Ministry of Colleges and Universities.  

The proofs were first generated using GPT5.6-Luna and then extensively edited and restructured by the author for clarity and readability with the help of versions up to GPT6.2-Sol. 

\end{acknowledgments}

\end{document}